\documentclass[aip,jcp,reprint,amsmath,amssymb,nofootinbib,longbibliography]{revtex4-2}

\usepackage{xr-hyper}
\usepackage{siunitx}
\usepackage{graphicx}
\usepackage{booktabs}
\usepackage{microtype}
\usepackage{xcolor}
\usepackage[colorlinks=true,allcolors=blue]{hyperref}
\usepackage[capitalise]{cleveref}

\usepackage{placeins}

\newcommand{\sgOpDG}{30}

\newcommand{\sgOpDGSalt}{15}

\newcommand{\sgDropletWidth}{3.678}

\newcommand{\sgCellSize}{0.8}

\newcommand{\sgDropRadiusCells}{12.686}

\newcommand{\sgBoxCells}{160}

\newcommand{\sgDiffusionLu}{0.1412}

\newcommand{\sgBarrierForce}{0.01}

\newcommand{\sgDropFieldReduced}{7.95\times10^{-3}}

\newcommand{\sgSchmidtOuter}{1.1}

\newcommand{\sgTimeStepPs}{2.26}

\newcommand{\sgDiffusionSI}{4.0\times10^{-8}}

\newcommand{\sgEtaOuterSIRounded}{4.47\times10^{-5}}

\newcommand{\sgLimitLinKT}{5}

\newcommand{\sgLimitExpKT}{8}

\newcommand{\sgLimitSGKT}{33}

\newcommand{\sgCostSGOverheadPct}{13}

\DeclareSIUnit\molar{M}

\newcommand{\kT}{k_{B}T}
\newcommand{\dU}{\Delta U}
\newcommand{\dG}{\Delta G}
\newcommand{\wninety}{w_{90}}

\newcommand{\vc}[1]{\mathbf{#1}}

\newcommand{\ftitle}[1]{{\bf #1}}
\newcommand{\fsub}[1]{(#1)}

\graphicspath{{figures/}}

\newcommand{\papertitle}{Strong ion partitioning at diffuse liquid--liquid interfaces
in lattice-Boltzmann electrokinetics}

\begin{document}

\title{\papertitle}

\author{Alexander Reinauer}
\affiliation{Institute for Computational Physics, University of Stuttgart, Stuttgart,
Germany}
\author{Christian Holm}
\email{holm@icp.uni-stuttgart.de}
\affiliation{Institute for Computational Physics, University of Stuttgart, Stuttgart,
Germany}

\date{\today}

\begin{abstract}
Ions that partition between immiscible liquids can charge the interface between them. The partition is set by the Gibbs transfer energy, which for small ions between water and an organic solvent can reach ten times the thermal energy $\kT$ or more.
In lattice-Boltzmann simulations, this energy changes across a diffuse interface a few cells wide, where existing ion fluxes distort the equilibrium or require many ion updates per fluid step.
Of four link fluxes compared in a colour-gradient lattice-Boltzmann model, the Scharfetter--Gummel flux, like the harmonic mean, reproduces the equilibrium across a flat interface about four cells wide for transfer energies up to $30\,\kT$, with one ion update per fluid step even at a raised ion diffusivity.
It also gives the exact drift under a uniform force, and its largest stable time step follows from its link coefficients. Existing lattice models can adopt it for ion transport by changing only the flux formula.
Steady ion transport and electro-osmotic flow agree with reference solutions.
Cancelling the opposing transfer-energy forces on ions and fluid before discretising conserves the total momentum in a periodic simulation of a charged drop in an applied field, whereas discretising them separately does not.
At a solid wall, a wetting gradient imposed only where the interface meets the wall sets the contact angle without disturbing the ions along the rest of the wall.
The model assumes a uniform permittivity, and the ions do not change the interfacial tension.

\end{abstract}

\maketitle

\section{Introduction}
\label{sec:introduction}

Charged liquid--liquid interfaces occur in emulsions, in drop electrophoresis and during oil displacement in porous rock~\cite{samec04a,vlahovska19a,sheng14a}.
Models often prescribe the interfacial charge. It can, however, also emerge when ions partition between immiscible fluids. The charge, the potential difference between the phases and the electrokinetic response then all follow from the same free energy~\cite{onuki06a,bier08a,leunissen07a}.
The partition is set by the Gibbs transfer energy, the change in solvation free energy of an ion between the two liquids. For small ions between water and organic solvents it can reach $10\,\kT$ or more~\cite{sabela92a}, so that ion densities differ by many orders of magnitude between the phases.
Simulations that resolve this partition together with the flow can address mobile ions, applied fields and moving interfaces, as they occur in pore-scale electrokinetics~\cite{huang26a} and drop electrophoresis.

Continuum descriptions of charged two-phase flow range from leaky-dielectric models, which represent the interface by jumps in conductivity and permittivity~\cite{saville97a}, to phase-field models, which couple the Navier--Stokes equations to charge transport and resolve the diffuse layers~\cite{campillofunollet12a,lin12a,linga19a}.
Lattice-Boltzmann electrokinetics solves such equations on the lattice of the fluid solver~\cite{capuani04a,rempfer16a,kuron16a}. The ion densities are stored in the lattice cells and change through fluxes between neighbouring cells. The update is explicit and usually takes one ion update per fluid step, which keeps the method local.
Implicit drift--diffusion and Poisson--Nernst--Planck schemes avoid a time-step limit~\cite{mirzadeh14a,liu14a,ding19a,hu20b,shen21a}, but require the solution of a system of equations in every step.
Two-phase versions make the solvation energy of the ions depend on the local phase field.
\citeauthor{rotenberg10a}~\cite{rotenberg10a} combined a free-energy fluid model with the flux of \citeauthor{capuani04a}~\cite{capuani04a}, which uses the arithmetic mean of Boltzmann factors and is referred to here as the exponential average.
\citeauthor{rivas18a}~\cite{rivas18a} coupled a Shan--Chen fluid model to a linearised flux and reported growing deviations from a sharp-interface equilibrium near the interface as the transfer energy increased.
Both studies used transfer energies of a few $\kT$.

Larger transfer energies are demanding for a lattice scheme. In a single fluid, the potential across a double layer is spread over a Debye length of several cells. Unless the surface is strongly charged, it amounts to a few $\kT/e$, and the ion energy changes by about one $\kT$ or less between neighbouring cells. At a liquid--liquid interface, by contrast, the full transfer energy falls across the diffuse interface. To keep simulations affordable, this interface spans only a few cells, and the ion energy can then change by ten $\kT$ or more between neighbouring cells.
The two existing fluxes fail at such steep links for different reasons. The linearised flux of Ref.~\cite{rivas18a} shifts the equilibrium partition and, above a drop of two $\kT$ per link, can give negative densities. The exponential average of Ref.~\cite{rotenberg10a} keeps the equilibrium exact, but its largest stable time step falls exponentially with the drop per link. This matters most when the ion diffusivity is increased above its physical value to shorten the relaxation of the ions, as is done here. At an interface about four cells wide, the linearised flux loses guaranteed positivity above about $\sgLimitLinKT\,\kT$ at any diffusivity. At the diffusivity used here, the exponential average becomes unstable above about $\sgLimitExpKT\,\kT$.

The Scharfetter--Gummel flux was developed for the same situation in semiconductor device simulation, where the potential can change by many $\kT$ between grid points~\cite{scharfetter69a,selberherr84a}. It keeps the equilibrium exact and remains stable up to about $\sgLimitSGKT\,\kT$ at the same time step. The change to an existing code is small. A code with the linearised flux multiplies its diffusive term by one factor, and a code with the exponential average uses a different mean of the Boltzmann factors (\cref{sec:disc-fluxes}). We compare the Scharfetter--Gummel flux with the two existing fluxes and with the harmonic mean of the Boltzmann factors, and estimate the largest stable time step of each from its link coefficients.

The large transfer energy affects two more parts of the model. The first is the force on the fluid. The solvation energy pushes the ions towards their preferred phase and, by reaction, the fluid in the opposite direction. Both forces scale with the transfer energy, and in a periodic box their sum must vanish for the total momentum to be conserved. Discretised separately, a small mismatch between them becomes a large net force. We cancel them before discretising, which changes only how the force on the fluid is assembled (\cref{sec:model-coupling}), and test the result on a charged drop in an applied field (\cref{sec:planar-flow}).

The second is the wall. A common wetting condition sets the contact angle by prescribing the phase-field gradient at the wall~\cite{briant04a,briant04b}. Since it acts along the whole wall, it shifts the composition next to the wall slightly, even far from the contact line. With a large transfer energy, the ions respond to this shift and are depleted or enriched there as well. We restrict the prescribed gradient to where the interface meets the wall, which changes only the value set at the wall nodes (\cref{sec:wetting}).

We implement and test the three changes in a colour-gradient lattice-Boltzmann model (\cref{sec:model}). The flux acts only on the ion densities for a given phase field and therefore applies unchanged to the free-energy and Shan--Chen models of Refs.~\cite{rotenberg10a,rivas18a}. The window applies to any lattice-Boltzmann wetting scheme that acts along the whole wall, since it only restricts the action of the wall on the phase field to where the interface meets the wall. For the force, we expect the same, but whether a fluid solver conserves momentum with it also depends on how the solver applies a force. Together, the changes make the transfer energies of small ions accessible across an interface about four cells wide, with one ion update per fluid step.
Throughout, the model assumes a uniform permittivity, and the ions do not change the interfacial tension (\cref{sec:model}).

\section{Model}
\label{sec:model}

The fluid and ion solvers share the same lattice.
Unless stated otherwise, we use lattice units, in which the lattice spacing and the fluid time step are both one.

\subsection{Colour-gradient lattice Boltzmann}
\label{sec:model-cg}

The two fluids, $a$ and $b$, are described by two sets of populations $f^{a}_q$ and $f^{b}_q$ on a D3Q27 lattice (D2Q9 in two dimensions) with velocities $\vc{c}_q$ and weights $w_q$.
Their densities are $\rho_k = \sum_q f^{k}_q$, the total density is $\rho = \rho_a + \rho_b$, and the phase field
\begin{equation}
  \phi \;=\; \frac{\rho_a - \rho_b}{\rho_a + \rho_b}
  \label{eq:model-phi}
\end{equation}
is $+1$ in fluid $a$ and $-1$ in fluid $b$.
The two fluids share a velocity,
\begin{equation}
  \rho\vc{u} \;=\; \sum_k\Big(\sum_q \vc{c}_q f^{k}_q + \tfrac12\vc{F}_k\Big),
  \label{eq:model-u}
\end{equation}
where $\vc{F}_k$ is the force density on fluid $k$.
One time step consists of a collision, a perturbation that generates the interfacial tension, a recolouring that keeps the interface sharp, and streaming~\cite{gunstensen91a,reis07a,latvakokko05a,leclaire12a,leclaire17a}.

\emph{Collision:}
The colour-blind population $f_q = f^a_q + f^b_q$ is relaxed with a two-relaxation-time (TRT) collision towards the equilibrium
\begin{equation}
  f^{\mathrm{eq}}_q \;=\; \rho\, w_q\left[1 + \frac{\vc{c}_q\cdot\vc{u}}{c_s^2}
    + \frac{(\vc{c}_q\cdot\vc{u})^2}{2c_s^4} - \frac{u^2}{2c_s^2}\right],
  \label{eq:model-feq}
\end{equation}
with $c_s^2 = 1/3$ and the force included by Guo's scheme~\cite{guo02a}.
In the implementation, each colour relaxes towards the equilibrium in \cref{eq:model-feq} using its own density $\rho_k$, its own force $\vc{F}_k$ and the common velocity $\vc{u}$.
Both colours are relaxed with the same local relaxation rate $\omega(\phi)$, and the equilibrium and Guo's forcing term are linear in $\rho_k$ and $\vc{F}_k$. The sum of the two colours therefore evolves as the relaxed colour-blind population.
How the collision divides this sum between the colours does not matter, because the recolouring below uses only the colour-blind population and the colour densities, which the collision does not change.
The even moments relax at rate $\omega$, which sets the kinematic viscosity $\nu = c_s^2\left(1/\omega - 1/2\right)$. The odd moments relax at rate $\omega_{\mathrm{odd}}$, fixed by the TRT magic parameter $\Lambda = \left(1/\omega - 1/2\right)\left(1/\omega_{\mathrm{odd}} - 1/2\right) = 3/16$~\cite{ginzburg08b}.
Across the interface, the relaxation rate is interpolated as a function of $\phi$ between the bulk rates $\omega_a$ and $\omega_b$. It equals their harmonic mean at $\phi = 0$ and has a continuous derivative where it reaches the bulk values (\cref{SI-eq:model-omega})~\cite{grunau93a,reis07a}.

\emph{Perturbation:}
The interfacial tension is generated by adding to each colour
\begin{equation}
  \begin{gathered}
  \Delta f^{k}_q \;=\; \frac{A}{2}\,|\nabla\phi|
  \left[w_q\frac{(\vc{c}_q\cdot\nabla\phi)^{2}}{|\nabla\phi|^{2}} - B_q\right], \\
  A \;=\; \tfrac94\,\sigma_0\,\omega(\phi),
  \end{gathered}
  \label{eq:model-perturbation}
\end{equation}
where $\sigma_0$ is the tension parameter. The perturbation follows Ref.~\cite{reis07a} and uses the D3Q27 constants $B_0 = -16/81$, $B_1 = B_{\sqrt2} = 2/81$ and $B_{\sqrt3} = 7/648$ for the rest, face, edge and corner directions, respectively~\cite{leclaire17a}.
The constants $B_q$ satisfy $\sum_q B_q = c_s^2$, so that the perturbation conserves mass.
$\nabla\phi$ is evaluated with the isotropic finite-difference stencil of the lattice.
The sum of the two colour perturbations gives the operator of Ref.~\cite{leclaire17a}, which sets the target interfacial tension $\sigma_0$.
The values of $\sigma_0$ for the tests are listed in \cref{SI-tab:parameters,SI-tab:drop}. The tension measured from the Young--Laplace pressure of a drop is close to $\sigma_0$ (\cref{SI-tab:drop}).

\emph{Recolouring:}
The perturbed colour-blind population is then redistributed between the colours so that fluid $a$ is pushed along $\nabla\phi$ and fluid $b$ against it,
\begin{equation}
  \begin{gathered}
  f^{a,b}_q \;=\; \frac{\rho_{a,b}}{\rho}\,f_q
  \;\pm\; \beta\,\frac{\rho_a\rho_b}{\rho^{2}}\cos\theta_q\, \rho\, w_q , \\
  \cos\theta_q \;=\; \frac{\vc{c}_q\cdot\nabla\phi}{|\vc{c}_q|\,|\nabla\phi|},
  \end{gathered}
  \label{eq:model-recolour}
\end{equation}
following \citeauthor{latvakokko05a}~\cite{latvakokko05a}.
The recolouring parameter $\beta \in (0, 1]$ controls the interface width $\wninety$, measured between the $\phi = -0.9$ and $\phi = +0.9$ contours. \Cref{SI-tab:parameters} lists the values of $\beta$ and the resulting widths.
After recolouring, both sets of populations are streamed.
Neither perturbation nor recolouring depends on the ions. The phase field therefore does not respond to the ionic chemical potentials. The ions make no contribution to the interfacial tension, and electrocapillary effects are not included.

\subsection{Electrokinetics}
\label{sec:model-ek}

Each ion species $i$, with number density $n_i$, valence $z_i$ and diffusivity $D_i$, obeys the Nernst--Planck equation
\begin{equation}
  \partial_t n_i + \nabla\cdot(n_i\vc{u})
  \;=\; \nabla\cdot\big[D_i\left(\nabla n_i + n_i\nabla U_i\right)\big]
  \label{eq:model-np-continuous}
\end{equation}
in the flow $\vc{u}$ of \cref{eq:model-u}, with the reduced potential
\begin{equation}
  U_i \;=\; \frac{z_i e\left(\psi - \vc{E}\cdot\vc{x}\right) + g_i\,\phi}{\kT},
  \qquad g_i \;=\; \tfrac12\dG_i .
  \label{eq:model-U}
\end{equation}
The numerator contains the electrostatic energy in the potential $\psi$ and applied field $\vc{E}$, and the solvation energy $g_i\phi$ set by the Gibbs transfer energy $\dG_i$.
The transfer energy $\dG_i$ is the change in solvation energy from fluid $b$ ($\phi=-1$) to fluid $a$ ($\phi=+1$).
In equilibrium, $n_i \propto e^{-U_i}$. At equal electrostatic potential in both phases this gives $n_i^{(a)}/n_i^{(b)} = e^{-\dG_i/\kT}$.
A large positive $\dG_i$ excludes species $i$ from fluid $a$, whereas a large negative $\dG_i$ confines it there.

The potential follows from Poisson's equation,
\begin{equation}
  -\varepsilon\nabla^{2}\psi \;=\; \sum_i z_i e\, n_i ,
  \label{eq:model-poisson}
\end{equation}
with a uniform permittivity $\varepsilon = \varepsilon_0\varepsilon_r$, $\varepsilon_r = 80$.
We solve Poisson's equation by fast Fourier transform on the periodic box using the exact Green's function of the discrete nearest-neighbour Laplacian~\cite{rempfer16a}.

The uniform permittivity is the main physical simplification of the model. The transfer energy $\dG_i$ is the full difference in solvation free energy between the bulk phases, including its Born part, and can be taken from experiment or molecular simulation~\cite{sabela92a,wick08a}. The model therefore keeps what the transfer energies set: the partition of ions between the bulk phases and the potential difference between them.

The model omits the effects of a permittivity contrast in two places. In the electrostatics, there are no image charges, and at a given ion density the Debye length in the phase of lower permittivity is too long by the square root of the permittivity ratio. Across the interface, the solvation energy changes linearly with $\phi$ (\cref{eq:model-U}). Molecular simulations find solvation free-energy profiles across water--organic interfaces with a minimum or a barrier near the interface~\cite{wick08a,darvas13a}, and a varying permittivity alone can make ion profiles non-monotonic~\cite{fahrenberger15a}. Resolving this would require the self-energy of an ion in the permittivity that varies across the interface, which is beyond this work (see the outlook in \cref{sec:conclusion}).
All systems are electroneutral.
At solid walls we impose zero normal ion flux. The finite-volume update is described in \cref{sec:discretisation}.

\subsection{Coupling}
\label{sec:model-coupling}

The fluid advects the ions (\cref{eq:model-np-continuous}), the phase field contributes to the ion potential (\cref{eq:model-U}), and the ions exert a force on the fluid.
The ionic free energy is
\begin{equation}
  \begin{split}
  \mathcal{F} \;=\; {}& \sum_i \int \Big[\kT\, n_i\left(\ln n_i - 1\right)
    - z_i e\, n_i\,\vc{E}\cdot\vc{x} \\
    &+ g_i n_i\,\phi\Big]\,\mathrm{d}\vc{x}
    + \frac12\int\sum_i z_i e\, n_i\,\psi\,\mathrm{d}\vc{x},
  \end{split}
  \label{eq:model-free-energy}
\end{equation}
where $\psi$ solves \cref{eq:model-poisson} and $\phi$ depends on the fluid densities through \cref{eq:model-phi}.
The applied-field term represents the uniform drive locally. In the periodic solver it enters through the potential drop across each link.
The chemical potential of species $i$ is $\mu_i = \delta\mathcal{F}/\delta n_i = \kT\left(\ln n_i + U_i\right)$, with the reduced potential of \cref{eq:model-U}, and the diffusive--migrative flux of \cref{eq:model-np-continuous} is $\vc{j}_i = -(D_i/\kT)\,n_i\nabla\mu_i = -D_i(\nabla n_i + n_i\nabla U_i)$.
In the overdamped limit, the thermodynamic force density $-n_i\nabla\mu_i$ is passed to the fluid by friction, $\kT\,\vc{j}_i/D_i$.
Of this force, the transfer-energy part $-g_i n_i\nabla\phi$ acts between the ion and the phase field, and its reaction, $+g_i n_i\nabla\phi$, acts on the fluids.
In the sum of the friction and the reaction the transfer-energy forces cancel,
\begin{equation}
  \begin{aligned}
  \vc{f} &\;=\; \sum_i \frac{\kT}{D_i}\,\vc{j}_i \;+\; \sum_i g_i n_i\nabla\phi \\
  &\;=\; -\,\kT\sum_i\nabla n_i \;-\; \rho_{e}\left(\nabla\psi - \vc{E}\right),
  \end{aligned}
  \label{eq:model-force-continuum}
\end{equation}
where $\rho_e = \sum_i z_i e\, n_i$ is the mobile charge density.
We call the first line of \cref{eq:model-force-continuum} the friction form and the second the osmotic--electric form.
In an electroneutral periodic box without walls, the net force must integrate to zero to conserve momentum.

Existing two-phase lattice electrokinetic models obtain the fluid force from the ion link fluxes~\cite{rotenberg10a} or combine linearised friction with a pair force between ions and fluids~\cite{rivas18a}.
The friction form of \cref{eq:model-force-continuum} can be discretised term by term: the friction is taken from the transport flux, and the reaction is evaluated with a cell-centred gradient. We call this the direct coupling and use it for comparison in \cref{sec:planar-flow}.
With Scharfetter--Gummel transport, the direct coupling can cause the total fluid momentum to drift.
Summed over a periodic box, the plain differences $n_C - n_{nb}$ along a link direction add up to zero. The Scharfetter--Gummel flux, however, multiplies each difference by a weight that depends on the potential drop across that link (\cref{eq:disc-deff}), and the weighted differences do not in general add up to zero.
Across a steep interface, the transfer-energy part of the friction then no longer cancels the reaction, which is evaluated separately. Since both scale with the transfer energy, a small relative mismatch gives a large net force.
We therefore cancel them before discretising and discretise the osmotic--electric form of \cref{eq:model-force-continuum} with the linearised link formula of \cref{eq:disc-central}, which keeps the plain density differences.

Summing over all links of the stencil gives the force density on the fluid
\begin{equation}
  \vc{F}(\vc{x}) \;=\; \sum_i \frac{\kT}{2D_i}\sum_{\boldsymbol\ell}
    J^{\mathrm{lin}}_{i}\big|_{g_i = 0}(\vc{x}\to\vc{x}+\boldsymbol\ell)\;\boldsymbol\ell ,
  \label{eq:model-force}
\end{equation}
where $g_i=0$ in the link formula means that only the electric potential drop enters $\dU$. Each fluid receives the fraction $\rho_k/\rho$ of this force.
The ion densities are advanced with the transport flux of \cref{sec:discretisation}.
In a single fluid, \cref{eq:model-force} recovers the osmotic--electric coupling introduced by \citeauthor{rempfer16a}~\cite{rempfer16a} to reduce spurious flow.

In a periodic box without walls, the osmotic contribution sums to zero by the density-difference cancellation above.
The self-field contribution cancels because the periodic Poisson Green function is even and the paired link differences define an odd operator. The applied-field contribution is the total mobile charge times $\vc{E}$ and vanishes by electroneutrality.
The implementation also applies an equal and opposite solvation force to each colour. The pair cancels in the colour-blind collision and leaves the recoloured populations unchanged (\cref{sec:model-cg,SI-eq:model-solv-exchange}).

In continuum equilibrium the ion diffusion--migration fluxes vanish, and \cref{eq:model-force-continuum} reduces to $\sum_i g_i n_i\nabla\phi$.
For a planar or spherically symmetric interface, the pressure gradient can balance this force in a static solution.

Each time step starts with the fluid update.
We then update the charge density and potential, compute the link fluxes and coupling force using the new phase field and potential, and advance the ion densities.
The coupling force therefore enters the next fluid collision.

\section{Discretisation of the ion flux}
\label{sec:discretisation}

A finite-volume update advances the ion densities by exchanging mass between neighbouring cells along the links of the stencil,
\begin{equation}
  \begin{split}
  n_i(\vc{x}, t+1) \;=\; {}& n_i(\vc{x}, t) \\
  &- \sum_{\boldsymbol\ell}J_{i}(\vc{x} \to \vc{x}+\boldsymbol\ell) \\
  &- \sum_{\boldsymbol\ell}J^{\mathrm{adv}}_{i}(\vc{x} \to \vc{x}+\boldsymbol\ell),
  \end{split}
  \label{eq:disc-update}
\end{equation}
where both sums run over all neighbour links. The amount lost at one end of a link equals the amount gained at the other, so the update conserves the total amount of each species.
The advective flux $J^{\mathrm{adv}}_i$ is a first-order upwind flux and is the same for all discretisations below.
The link flux $J_i$ represents diffusion and migration in \cref{eq:model-np-continuous}.
Below, we suppress the species index and write $C$ for a cell and $nb = C + \boldsymbol\ell$ for its neighbour along the link $\boldsymbol\ell$. The change in reduced potential (\cref{eq:model-U}) across the link is
\begin{equation}
  \dU \;=\; U(nb) - U(C)
  \label{eq:disc-deltau}
\end{equation}
with a positive $\dU$ denoting an increase from $C$ to $nb$.

\subsection{Link fluxes}
\label{sec:disc-fluxes}

All link fluxes considered here are linear in the two densities they connect,
\begin{equation}
  \begin{gathered}
  J \;=\; \frac{D}{|\boldsymbol\ell|\,A_0}
    \Big[\, n_C\, a(\dU) \;-\; n_{nb}\, b(\dU) \,\Big], \\
  A_0 \;=\; \frac{1}{d}\sum_{\boldsymbol\ell}{}^{'}\,|\boldsymbol\ell| ,
  \end{gathered}
  \label{eq:disc-general}
\end{equation}
where the primed sum runs over one half of the stencil in $d$ dimensions.
The factor $A_0$ follows Ref.~\cite{rempfer16a} and normalises the stencil to recover isotropic diffusion with diffusivity $D$ in the continuum limit.
All fluxes considered here have the reverse-link symmetry $b(x) = a(-x)$, so that one function $a$ describes each flux.
The link flux recovers $-D(\nabla n + n\nabla U)$ as the lattice spacing tends to zero if $a(x) = 1 - x/2 + O(x^{2})$, which all fluxes below satisfy (\cref{SI-eq:disc-consistency}).
Three further properties govern the flux at an interface with large $|\dU|$.

(i) \emph{Exact equilibrium.} For the flux in \cref{eq:disc-general} to vanish at the Boltzmann ratio $n_{nb}/n_C = e^{-\dU}$, the coefficients must satisfy $b(x)/a(x) = e^{x}$.

(ii) \emph{Non-negative link coefficients.} The explicit update can preserve non-negative densities for every state only if $a, b \geq 0$.
A negative $b$ drives an empty cell next to an occupied one to a negative density, regardless of how small the time step is.
Because of the reverse-link symmetry, a negative $a$ is a negative $b$ of the reverse link.

(iii) \emph{Exact drift.} A uniform density $n$ subject to a uniform force has the pure drift flux $-D n\,\dU/(|\boldsymbol\ell|A_0)$. The link flux \cref{eq:disc-general} reproduces this if and only if $a(\dU) - b(\dU) = -\dU$.

How large $|\dU|$ becomes at an interface depends on the transfer energy and on the interface width. For a $\tanh$ interface of width $\wninety$, the peak gradient of the solvation contribution to the reduced potential is, in lattice units,
\begin{equation}
  s \;=\; \mathrm{artanh}(0.9)\,\frac{|\dG|}{\kT\,\wninety}.
  \label{eq:disc-s}
\end{equation}
We use $s$ as the nominal peak drop per link. It bounds the solvation contribution across an aligned link, whose actual value depends on how the interface lies on the grid.

The four fluxes discussed below, two of which are in use in lattice electrokinetics, are summarised in \cref{tab:fluxes}.

\begin{table*}[t]
  \centering
  \caption{\ftitle{Link fluxes.}
  Fluxes of the form \cref{eq:disc-general} with $b(x) = a(-x)$. The table indicates which fluxes reproduce the Boltzmann equilibrium (i), when their link coefficients are non-negative (ii), and how their drift coefficient $a-b$ compares with the exact value $-\dU$ (iii).
  The last column gives the contribution of the links crossing the interface to the diagonal of the link operator, divided by $D$, when the potential changes by $\pm s$ towards the adjacent planes (\cref{sec:disc-bounds}).}
  \label{tab:fluxes}
  \setlength{\tabcolsep}{4pt}
  \begin{tabular}{lccccc}
    \toprule
    flux & $a(\dU)$ & equilibrium & positivity & drift $a - b$ & $a(s) + a(-s)$ \\
    \midrule
    linearised & $1 - \dU/2$ & no & $|\dU| \leq 2$ & $-\dU$ & $2$ \\
    exponential average & $(1 + e^{-\dU})/2$ & exact & yes & $-\sinh\dU$ & $1 + \cosh s$ \\
    harmonic mean & $2/(1 + e^{\dU})$ & exact & yes & $-2\tanh(\dU/2)$ & $2$ \\
    Scharfetter--Gummel & $\dU/(e^{\dU} - 1)$ & exact & yes & $-\dU$ & $s\coth(s/2)$ \\
    \bottomrule
  \end{tabular}
\end{table*}

\begin{figure*}[t]
  \centering
  \includegraphics[width=\textwidth]{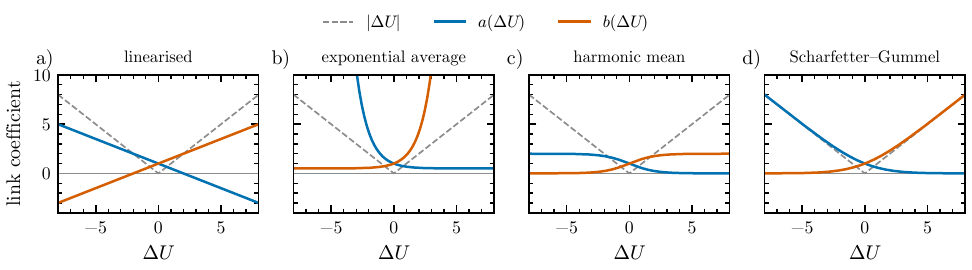}
  \caption{\ftitle{Link coefficients.}
  Coefficients $a$ (of the cell's own density) and $b$ (of the neighbour's density) of \cref{eq:disc-general} as functions of the potential drop $\dU$ across the link for \fsub{a} the linearised flux, \fsub{b} the exponential average of \citeauthor{capuani04a}, \fsub{c} the harmonic mean, \cref{eq:disc-harmonic}, and \fsub{d} the Scharfetter--Gummel flux.
  Dashed: $|\dU|$, the upstream coefficient of the exact flux in the drift-dominated limit.}
  \label{fig:coefficients}
\end{figure*}

\emph{The linearised flux:}
Discretising \cref{eq:model-np-continuous} by replacing the gradient along the link by a difference and the density on the link by the mean of its two ends, $n \to \tfrac12(n_C + n_{nb})$, gives
\begin{equation}
  \begin{gathered}
  J^{\mathrm{lin}}
  \;=\; \frac{D}{|\boldsymbol\ell|\,A_0}
    \left[\,(n_C - n_{nb}) \;-\; \frac{n_C + n_{nb}}{2}\,\dU \,\right], \\
  a = 1 - \frac{\dU}{2},\quad b = 1 + \frac{\dU}{2},
  \end{gathered}
  \label{eq:disc-central}
\end{equation}
the form found in lattice-Boltzmann electrokinetics codes~\cite{rempfer16a,kuron16a,weik19a}.
It carries the exact drift flux, property (iii), but guarantees neither (i) nor (ii).
Setting the bracket of \cref{eq:disc-central} to zero gives the density ratio at which the flux vanishes, $n_{nb}/n_C = (1 - \dU/2)/(1 + \dU/2)$.
This ratio and the Boltzmann ratio $e^{-\dU}$ first differ at order $\dU^{3}$, consistent with the discretisation errors shown in \citeauthor{rempfer16a}~\cite{rempfer16a}.
The error persists at steady state and decreases as the lattice resolves the same interface more finely.
Errors in partitioning affect the interfacial charge and can propagate to the potential and velocity.

One coefficient vanishes at $|\dU| = 2$ and becomes negative for larger values. The resulting loss of positivity is a familiar failure of central differencing for convection-dominated transport~\cite{patankar80a}.
At an interface width of a few lattice cells, as used in this work, $s$ exceeds two at a transfer energy of a few $\kT$, well below those of small ions between water and an organic solvent.

\emph{The exponential average:}
\citeauthor{capuani04a}~\cite{capuani04a} used the Slotboom variable $ne^{U}$~\cite{slotboom73a} to write the flux as $-De^{-U}\nabla(ne^{U})$. The factor $e^{-U}$ is then averaged arithmetically across the link,
\begin{equation}
  \begin{gathered}
  J^{\mathrm{exp}}
  \;=\; \frac{D}{|\boldsymbol\ell|\,A_0}\,\frac{e^{-U_C} + e^{-U_{nb}}}{2}
    \Big[\, n_C e^{U_C} - n_{nb} e^{U_{nb}} \Big], \\
  a = \frac{1 + e^{-\dU}}{2},\quad b = \frac{1 + e^{\dU}}{2}.
  \end{gathered}
  \label{eq:disc-capuani}
\end{equation}
The flux reproduces the Boltzmann equilibrium, and both coefficients are positive for every $\dU$, therefore satisfying (i) and (ii).
The drift coefficient $a-b=-\sinh\dU$ overestimates the drift magnitude, and the upstream coefficient grows exponentially with $|\dU|$ (\cref{fig:coefficients}(b)).

\emph{Other averages:}
The exponential average belongs to a family of fluxes of the form $J \propto M\,[n_C e^{U_C} - n_{nb} e^{U_{nb}}]$. Any positive mean $M$ of the Boltzmann factors at the two ends of the link gives properties (i) and (ii).
The choice of average controls how fast the coefficients grow and how accurately the flux represents drift~\cite{liu14a,ding23a,heida21a}.
The geometric mean, $M = e^{-(U_C + U_{nb})/2}$, gives $a = e^{-\dU/2}$ and $b = e^{\dU/2}$, which still grow exponentially, with half the exponent.
The harmonic mean of $e^{-U_C}$ and $e^{-U_{nb}}$ gives
\begin{equation}
  a \;=\; \frac{2}{1 + e^{\dU}}, \qquad b \;=\; \frac{2}{1 + e^{-\dU}},
  \label{eq:disc-harmonic}
\end{equation}
which stay between zero and two at every $\dU$ (\cref{fig:coefficients}(c)).

The drift coefficient $a-b=-2\tanh(\dU/2)$ saturates at large $|\dU|$, where its magnitude approaches a fraction $2/|\dU|$ of the exact value. The harmonic mean can nevertheless be the most accurate average for weak gradients~\cite{heida21a}.

\emph{The Scharfetter--Gummel flux:}
The Scharfetter--Gummel flux follows from solving a steady transport problem along the link.
On the link, parametrised by $\xi \in [0, |\boldsymbol\ell|]$, the one-dimensional Nernst--Planck flux is
\begin{equation}
  J \;=\; -D\left(\frac{\mathrm{d}n}{\mathrm{d}\xi}
                  + n\,\frac{\mathrm{d}U}{\mathrm{d}\xi}\right).
  \label{eq:disc-np1d}
\end{equation}
With uniform flux $J$ and a linear potential $U$ along the link, $\mathrm{d}U/\mathrm{d}\xi = \dU/|\boldsymbol\ell|$ and the equation is a linear ordinary differential equation with constant coefficients.
Integrating with the factor $e^{\xi\dU/|\boldsymbol\ell|}$ between the two cells and applying the stencil normalisation gives
\begin{equation}
  \begin{gathered}
  J^{\mathrm{SG}}
  \;=\; \frac{D}{|\boldsymbol\ell|\,A_0}
    \big[n_C\,B(\dU) - n_{nb}\,B(-\dU)\big], \\
  B(x) \;=\; \frac{x}{e^{x}-1},
  \end{gathered}
  \label{eq:disc-sg}
\end{equation}
with $B(0) = 1$.
This flux is standard in semiconductor device simulation~\cite{scharfetter69a,selberherr84a,brezzi89a} and is also used in finite-volume Nernst--Planck solvers~\cite{fuhrmann15a,gaudeul22a}. In convection--diffusion problems it is known as exponential fitting~\cite{degallen55a,ilin69a,chang70a}.
The identity $B(-x) = e^{x}B(x)$ makes the bracket vanish for the Boltzmann ratio. Since $B$ is positive and $B(x) - B(-x) = -x$, the flux satisfies all three properties for every $\dU$, and its upstream coefficient grows only linearly with $|\dU|$ (\cref{fig:coefficients}(d)).
Together, (i) and (iii) uniquely determine the coefficients in \cref{eq:disc-general}: $b = a\,e^{\dU}$ and $a - b = -\dU$ give $a = B(\dU)$.
Written as the averages above, it has $M = \dU/(e^{U_{nb}} - e^{U_C})$, the inverse of the logarithmic mean of $e^{U}$ over the link~\cite{ding23a}. An existing implementation of the exponential average therefore needs only this mean in place of the arithmetic one.
The Scharfetter--Gummel flux can also be read as a correction of the linearised flux. With $B(x) = \tfrac{x}{2}\left[\coth\tfrac{x}{2} - 1\right]$, \cref{eq:disc-sg} becomes
\begin{equation}
  \begin{split}
  J^{\mathrm{SG}}
  \;=\; {}&\frac{D}{|\boldsymbol\ell|\,A_0}
    \Big[\,\frac{\dU}{2}\coth\frac{\dU}{2}\,(n_C - n_{nb}) \\
      &\phantom{\frac{D}{|\boldsymbol\ell|\,A_0}\Big[\,}- \frac{n_C+n_{nb}}{2}\,\dU\,\Big].
  \end{split}
  \label{eq:disc-deff}
\end{equation}
This is \cref{eq:disc-central} with the diffusive difference multiplied by $(\dU/2)\coth(\dU/2) \geq 1$. The drift term is unchanged.
Where the potential varies slowly, the factor is close to one and the two fluxes agree.
On a steep link it grows as $|\dU|/2$, and this additional diffusion restores the equilibrium and the positivity that the linearised flux loses.
An existing implementation of the linearised flux therefore needs only this factor, and its boundary treatments carry over unchanged.

\Cref{fig:coefficients} compares the link coefficients over the range from weak to strong drift.
For $|\dU| \gg 1$ the exact flux is carried by the upstream density alone, $D\,n_{\mathrm{up}}|\dU|/(|\boldsymbol\ell|A_0)$, since diffusion carries information against the drift only over a boundary layer of width $|\boldsymbol\ell|/|\dU|$.
In this upwind limit the upstream coefficient equals $|\dU|$ and the downstream coefficient vanishes.
This is a stronger condition than property (iii), which fixes only the difference $a - b$ and therefore the flux between two cells of equal density.
The linearised flux has the exact difference but splits it between the two ends of the link, with an upstream coefficient $1 + |\dU|/2$ and a downstream coefficient $1 - |\dU|/2$.
Of the four fluxes, only the Scharfetter--Gummel flux approaches the upwind limit~\cite{heida21a}.

\subsection{Positivity and stability of the explicit update}
\label{sec:disc-bounds}

Ions and fluid can be advanced with one common time step only if the explicit ion update is stable at that step.
At a steep interface, growth in the link coefficients reduces the largest stable lattice diffusivity $D$.
At fixed physical diffusivity and lattice spacing, a limit on $D$ is a limit on the ion time step.
This limit matters here because the lattice diffusivity is chosen close to the kinematic viscosity (\cref{sec:planar}). At the Schmidt number of small ions in water, $D$ would instead be several hundred times smaller. This is far below the limits derived here for the harmonic mean and the Scharfetter--Gummel flux, but the exponential average would still become unstable within the range of transfer energies tested here. The ions would also need correspondingly more fluid steps to relax. Properties (i) and (ii), in contrast, do not depend on $D$, so the partition error and the negative densities of the linearised flux remain at any time step.
We estimate this limit for a fixed potential and without advection.
Both neglected effects add to the outflow of a cell: advection by up to about the flow speed in lattice units, and a potential that responds to the ions through the relaxation of the charge density at the rate $D/\lambda_D^2$, with $\lambda_D$ the Debye length. In practice, the limit is therefore expected to be lower than the estimate.
In the tests here, both contributions are small. The flow speed is far below one, and the simulations in \cref{sec:planar-timestep}, which solve for the potential in every step, follow the estimated limits.

For a fixed potential, the update \cref{eq:disc-update} is linear in the densities of one species, $\vc{n}(t+1) = (\mathbf{1} - \mathbf{L})\,\vc{n}(t)$, with the link operator
\begin{equation}
  \mathbf{L}_{C,C} \;=\; \sum_{\boldsymbol\ell}\frac{D\,a(\dU_{\boldsymbol\ell})}{|\boldsymbol\ell|\,A_0},
  \qquad
  \mathbf{L}_{C,nb} \;=\; -\,\frac{D\,b(\dU_{\boldsymbol\ell})}{|\boldsymbol\ell|\,A_0}.
  \label{eq:disc-operator}
\end{equation}
The diagonal entry is the fraction of its content that cell $C$ sends to its neighbours in one step. The off-diagonal entries are the negatives of the inflow coefficients from the neighbours.
If $b \geq 0$ on every link, the update keeps all densities non-negative as long as no cell sends out more than it holds, $\mathbf{L}_{C,C} \leq 1$.
For fluxes of the form $-De^{-U}\nabla(ne^{U})$, this is the time-step condition of \citeauthor{liu14a}~\cite{liu14a}.
Beyond this positivity limit the update remains stable as long as no eigenmode of $\mathbf{L}$ grows, which requires $|1-\lambda| \leq 1$ for every eigenvalue $\lambda$.
The fluxes that preserve the Boltzmann equilibrium satisfy detailed balance, so the eigenvalues of $\mathbf{L}$ are real and non-negative (\cref{SI-eq:disc-quadratic}).
Stability then requires $\lambda_{\max}\leq 2$. Each mode with $0<\lambda<2$ decays, alternating in sign when $\lambda>1$.
The largest eigenvalue lies between the largest diagonal entry and twice that entry because each cell's outflow reduces its own density and increases the densities of its neighbours by the same total amount.
The stability limit on $D$ therefore lies between the positivity limit and twice that value.
These bounds do not apply to the linearised flux. Without property (i) it does not satisfy detailed balance, and its eigenvalues can be complex. Its stability limit follows directly from the condition $|1-\lambda| \leq 1$.

Both limits are thus set by the largest outflow from a cell.
It can be estimated at a planar interface normal to a lattice axis, where the reduced potential changes approximately linearly near the centre of the interface.
Every link to the next lattice plane up the potential then sees the drop $s$ of \cref{eq:disc-s}, every link to the plane below sees $-s$, and the links within the plane see no drop.
The weights $1/(|\boldsymbol\ell|A_0)$ of the links to each adjacent plane sum to one on D2Q9 and D3Q27, which gives
\begin{equation}
  \mathbf{L}_{CC} \;\simeq\; D\,\big[\,a(s) + a(-s) + c_\perp\,\big],
  \label{eq:disc-diagonal}
\end{equation}
with $c_\perp$ the summed weight of the links within the plane (\cref{SI-eq:disc-cperp}).
Without a potential, $s = 0$, and positivity requires $D \leq 1/(2 + c_\perp)$.
The last column of \cref{tab:fluxes} gives $a(s) + a(-s)$.
For the harmonic mean it equals two at every $s$, so that in this local estimate its limits are those of diffusion without a potential.
It grows linearly at large $s$ for the Scharfetter--Gummel flux and exponentially for the exponential average.
The largest stable diffusivity therefore falls approximately as $1/s$ for the Scharfetter--Gummel flux and as $1/\cosh s$ for the exponential average.
These estimates are compared with the full operator and with simulations in \cref{sec:planar-timestep}.

\subsection{Implementation}
\label{sec:disc-implementation}

The lattice-Boltzmann and electrokinetic kernels are generated with pystencils and lbmpy~\cite{bauer19a,bauer21b}.
We evaluate the Scharfetter--Gummel function $B(x)$ with a series for $|x| < 10^{-3}$ to avoid cancellation in $e^{x}-1$. Outside this range we use the closed form.
The bracket in \cref{eq:disc-sg} is rearranged as $(n_C - n_{nb})B(\dU) - n_{nb}\dU$, so that only a single exponential per link is evaluated.
The linearised flux, the exponential average and the harmonic mean are generated from the same expression for $\dU$, and all four fluxes are available in the released code~\cite{reinauer26d}, the exponential average as a patch of the flux kernel.
Compared with the linearised flux, the Scharfetter--Gummel flux increases the wall time per step of the coupled simulation by about $\sgCostSGOverheadPct\,\%$ (\cref{SI-tab:cost}).

\section{Verification}
\label{sec:planar}

\begin{figure*}[t]
  \centering
  \includegraphics[width=0.85\textwidth]{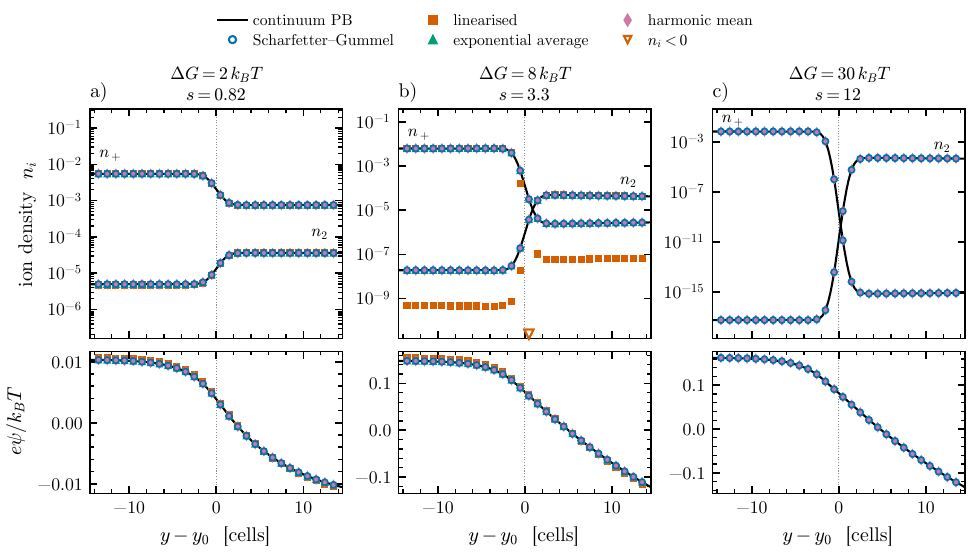}
  \caption{\ftitle{Equilibrium of a charged planar interface.}
  Densities of the salt cation $n_{+}$ and of the carrier $n_2$ (top) and the electrostatic potential (bottom) across one interface of the planar slab for transfer energies \fsub{a} $\dG = 2\,\kT$, \fsub{b} $8\,\kT$, and \fsub{c} $30\,\kT$.
  Lines: continuum equilibrium, \cref{eq:planar-pb}, for the simulated phase field.
  Symbols: lattice with the four link fluxes.
  Open triangles on the lower axis mark negative densities.
  Missing symbols for a flux indicate that its update diverged.}
  \label{fig:planar}
\end{figure*}

All tests use an ion diffusivity $D = \sgDiffusionLu$, comparable to the kinematic viscosity of the outer fluid (Schmidt number $\sgSchmidtOuter$). In physical units, the lattice spacing is \qty{\sgCellSize}{\nano\meter} and the time step \qty{\sgTimeStepPs}{\pico\second}. The ion diffusivity, \qty[parse-numbers=false]{\sgDiffusionSI}{\meter\squared\per\second}, is thus twenty times that of a small ion in water, while the outer viscosity, \qty[parse-numbers=false]{\sgEtaOuterSIRounded}{\pascal\second}, is one twentieth of that of water.

Their product, which sets the dimensionless ionic drag coefficient~\cite{obrien78a}, therefore equals that of KCl in water. This choice lowers the Schmidt number from several hundred to about one, so that the ions relax within fewer fluid steps. As a consequence, momentum spreads only about as fast as the ions, and transients, such as the relaxation towards equilibrium or the onset of flow after the field is switched on, do not follow the physical time course. The equilibrium and the steady state, however, are not affected. The equilibrium does not depend on the transport coefficients. At the small Reynolds numbers of the tests, below $0.1$ for the drop, the steady state under a field depends on viscosity and diffusivity only through their product, which is that of KCl in water.
The planar equilibrium and electro-osmotic flow tests use the same interface width as the charged drop, $\wninety \approx \sgDropletWidth$ cells.
The equilibrium, time-step and barrier tests compare all four fluxes.
\Cref{SI-tab:parameters,SI-tab:drop} list the test parameters.

\subsection{Equilibrium partition}
\label{sec:planar-analytic}

To test equilibrium partitioning, we place a slab of fluid $a$ in fluid $b$ in a two-dimensional periodic box (D2Q9 stencil).
The box contains a monovalent salt whose cation and anion both have transfer energy $+\dG$, and a third species, the anionic carrier, with transfer energy $-\dG$. The salt ions are excluded from the slab and the carrier is confined to it.
At equilibrium, the negatively charged slab is screened by diffuse layers in the surrounding fluid.
The salt concentration is chosen such that the Debye length in fluid $b$ is comparable to the interface width.

\begin{figure}[t]
  \centering
  \includegraphics[width=\columnwidth]{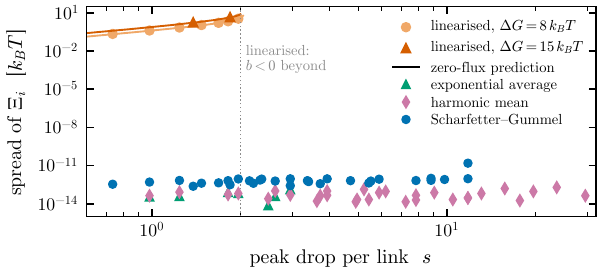}
  \caption{\ftitle{Partition error.}
  Spread of $\Xi_i$, \cref{eq:planar-lambda}, over the frozen slab as a function of the peak drop per link $s$, for every converged run of the sweep with non-negative densities.
  Lines show the zero-flux prediction for the linearised flux at each transfer energy. The prediction uses the ratio $(1-\dU/2)/(1+\dU/2)$ in place of $e^{-\dU}$ on each link across the interface and includes only the solvation contribution to $\dU$.
  The dotted line marks the nominal threshold $s = 2$ for the loss of positivity of the linearised flux.}
  \label{fig:partition}
\end{figure}

As a reference, we solve the one-dimensional continuum equilibrium on a finer grid, using the simulated phase field $\phi(y)$, box length $L_y$ and amount $N_i$ of each species per unit cross-sectional area. The ion densities and potential satisfy
\begin{equation}
  \begin{gathered}
  n_i(y) \;=\; N_i\,\frac{e^{-U_i(y)}}{\int_0^{L_y} e^{-U_i(y')}\,\mathrm{d}y'}, \\
  -\varepsilon\,\frac{\mathrm{d}^{2}\psi}{\mathrm{d}y^{2}} \;=\; \sum_i z_i e\, n_i(y),
  \end{gathered}
  \label{eq:planar-pb}
\end{equation}
with $U_i$ from \cref{eq:model-U}.
Comparing with the equilibrium of the same diffuse profile isolates the error of the flux. A comparison with a sharp-interface solution, as in Ref.~\cite{rivas18a}, also contains the physical difference between a diffuse and a sharp interface.
The closed-form Donnan and Gouy--Chapman solution for a sharp interface is compared with the lattice in the supplementary material (\cref{SI-fig:sharp}).

\begin{figure*}[t]
  \centering
  \includegraphics[width=\textwidth]{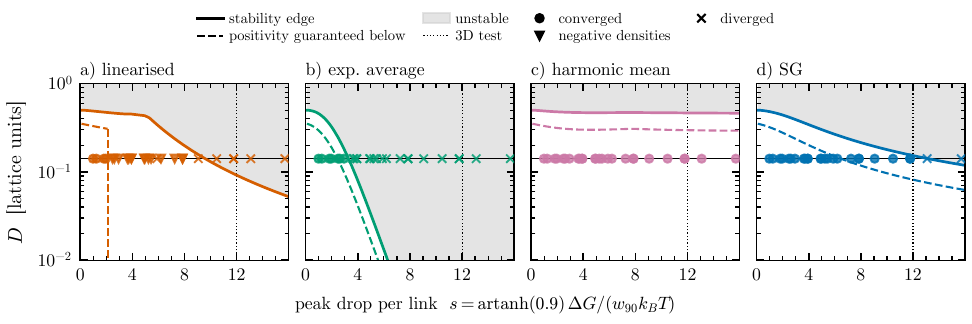}
  \caption{\ftitle{Time-step limits of the explicit ion update.}
  Largest stable lattice diffusivity (solid curve, with the unstable region shaded) and largest diffusivity that guarantees positivity for every state (dashed curve). The limits come from the spectrum and diagonal of the link operator in \cref{eq:disc-operator}, evaluated without the electrostatic potential on a frozen slab with the interface width of the three-dimensional test. The nominal peak drop per link is varied for \fsub{a} the linearised flux, \fsub{b} the exponential average, \fsub{c} the harmonic mean and \fsub{d} the Scharfetter--Gummel flux.
  Horizontal line: diffusivity $D$ of this work (\cref{SI-tab:parameters}), with the outcome of every frozen-slab run at that diffusivity (symbols).
  The dotted line marks the peak drop for the charged-drop test.}
  \label{fig:feasible}
\end{figure*}

\Cref{fig:planar} shows that the three fluxes with an exact equilibrium agree closely with the continuum reference in the converged runs.
The Scharfetter--Gummel flux and the harmonic mean do so at all three transfer energies, including $30\,\kT$, where each density spans many orders of magnitude.
The linearised flux is accurate only at the lowest transfer energy.
At $8\,\kT$, the drop across the steepest link exceeds the positivity threshold. The linearised flux then yields negative densities within the interface and inaccurate bulk densities, with a much smaller error in the potential (\cref{fig:planar}(b)).
At $30\,\kT$ the updates of the linearised flux and of the exponential average diverge, because the diffusivity lies beyond their stability limits (\cref{sec:planar-timestep}).

To separate the effects of transfer energy and interface width, we relax the same three species without flow on a fixed $\tanh$ profile. We refer to this setup as the frozen slab.
The deviation from the Boltzmann distribution is measured by
\begin{equation}
  \Xi_i(\vc{x}) \;=\; \ln n_i(\vc{x}) + U_i(\vc{x}),
  \label{eq:planar-lambda}
\end{equation}
which is constant in the Boltzmann distribution. Its range over the domain, $\max_{\vc{x}}\Xi_i - \min_{\vc{x}}\Xi_i$, is the partition error in units of $\kT$.
\Cref{fig:partition} shows that the error of the linearised flux grows with the peak drop per link and follows the prediction from its link ratio, accumulated across the interface.
It is already a noticeable fraction of $\kT$ for $s < 1$ and reaches several $\kT$ near the positivity threshold $s = 2$.
The fluxes with an exact equilibrium reproduce the Boltzmann partition to round-off in every converged run.

\begin{figure*}[t]
  \centering
  \includegraphics[width=0.85\textwidth]{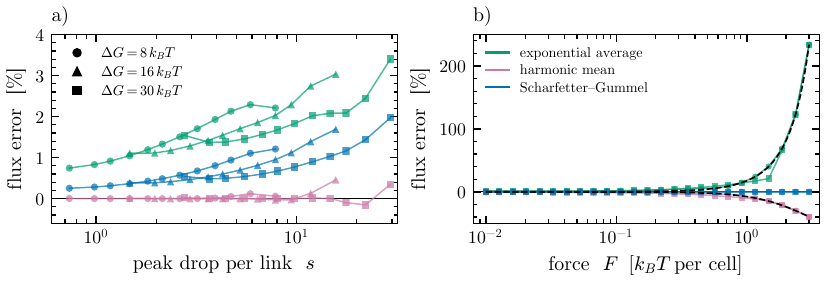}
  \caption{\ftitle{Barrier flux.}
  Relative error of the steady flux over a periodic barrier, using \cref{eq:planar-stratonovich} as the reference. \fsub{a} Error relative to the smooth $\tanh$ profile at weak forcing ($F = \sgBarrierForce\,\kT$ per cell) as a function of $s$, varied through the interface width, for $\dG = 8$, $16$ and $30\,\kT$. \fsub{b} Error relative to the piecewise-linear potential as a function of force, at the interface width of the three-dimensional test, for $\dG = 8\,\kT$ (circles) and $30\,\kT$ (squares).
  Dashed: drift error of the harmonic mean (lower) and the exponential average (upper) in a uniform force.
  The errors for the linearised flux lie outside the plotted ranges (\cref{SI-fig:drift}).}
  \label{fig:barrier}
\end{figure*}

\subsection{Time-step limits}
\label{sec:planar-timestep}

For each peak drop $s$, we assemble the link operator on the frozen slab from the solvation potential alone and compute the positivity and stability limits of \cref{sec:disc-bounds} (\cref{fig:feasible}).
As the drop increases, the largest stable diffusivity falls exponentially for the exponential average and approximately as $1/s$ for the Scharfetter--Gummel flux, and it changes little for the harmonic mean, as estimated in \cref{sec:disc-bounds}.
The frozen-slab runs at the diffusivity of this work, which also solve for the electrostatic potential, confirm these limits (symbols in \cref{fig:feasible}). For the three fluxes with an exact equilibrium, the runs converge below the stability limit and diverge beyond it.
The linearised flux also diverges beyond its stability limit.
The runs differ in interface width, whereas the curves in \cref{fig:feasible} are drawn for the width of the charged drop. The comparison with the limits evaluated at the width of each run is shown in \cref{SI-fig:feasible-map}.

\begin{figure*}[t]
  \centering
  \includegraphics[width=\textwidth]{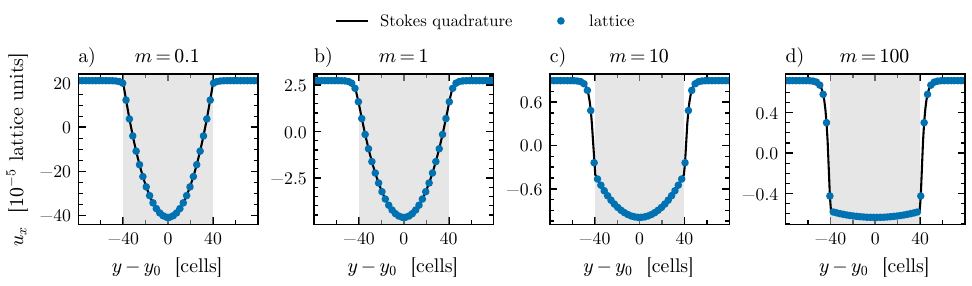}
  \caption{\ftitle{Electro-osmotic flow along a partitioning interface.}
  Velocity along the applied field as a function of the position $y$ across the periodic slab, measured from the slab centre $y_0$, for viscosity ratios \fsub{a} $m = 0.1$, \fsub{b} $1$, \fsub{c} $10$, and \fsub{d} $100$, with the momentum-conserving coupling and the Scharfetter--Gummel flux.
  Grey: fluid $a$, between the two $\phi = 0$ crossings.
  Symbols: lattice.
  Lines: double quadrature of the Stokes equation with the charge density and viscosity profiles of the simulation, without fitted parameters.}
  \label{fig:slip}
\end{figure*}

\subsection{Steady flux over a barrier under a uniform force}
\label{sec:planar-barrier}

We compare the fluxes away from equilibrium by driving a tracer across the frozen slab with a uniform force $F$. The tracer leaves the electrostatic potential unchanged. Its reduced potential is $U(x) = \tfrac12\dG\,\phi(x) - Fx$, where $\dG$ is in units of $\kT$ and $F$ in units of $\kT$ per cell.
Its steady flux is known in closed form for any $U$~\cite{risken96a},
\begin{equation}
  \frac{J}{D\,n(x_0)} \;=\; \frac{\left(1 - e^{-FL_x}\right)e^{U(x_0)}}
    {\int_{x_0}^{x_0+L_x} e^{U(x)}\,\mathrm{d}x},
  \label{eq:planar-stratonovich}
\end{equation}
with $L_x$ the period and $x_0$ any reference point, here a bulk cell.
We evaluate \cref{eq:planar-stratonovich} for two potential profiles.
The smooth $\tanh$ profile provides a continuum reference, for which the lattice error includes sampling the barrier at cell centres.
The piecewise-linear profile through the cell-centre values isolates the error of the link flux.
The lattice steady state is computed exactly on a one-dimensional chain of links (supplementary material).

At a weak force, the three fluxes with an exact equilibrium reproduce the barrier flux closely at every drop per link, and the harmonic mean is the most accurate (\cref{fig:barrier}(a)).
In linear response, each flux replaces the integral of the Boltzmann factor over the barrier by a sum over the links.
The harmonic mean applies the trapezoidal rule to the Boltzmann factor sampled at the cell centres, which is accurate for this smooth periodic barrier.
The Scharfetter--Gummel flux integrates the Boltzmann factor exactly for a potential that is linear between the cell centres, and its error is that of this interpolation.
The linearised flux gives an incorrect density on the high-energy side of the barrier, and this partition error can lead to flux errors of several orders of magnitude.
At strong forcing, drift dominates (\cref{fig:barrier}(b)).
The Scharfetter--Gummel flux then reproduces the piecewise-linear reference to numerical precision, whereas the harmonic mean underestimates the flux and the exponential average overestimates it, consistent with their uniform-force drift errors (\cref{tab:fluxes}).

The tests with flow that follow use the Scharfetter--Gummel flux. We chose it over the harmonic mean because it reproduces the drift under a uniform force, and its tighter time-step limit still lies above the diffusivity used here (\cref{fig:feasible}). The harmonic mean, in turn, is the better choice where the driving force beyond equilibrium stays well below one $\kT$ per cell, for example in equilibrium studies, or where the diffusivity has to lie above the stability limit of the Scharfetter--Gummel flux.

\begin{figure*}[t]
  \centering
  \includegraphics[width=\textwidth]{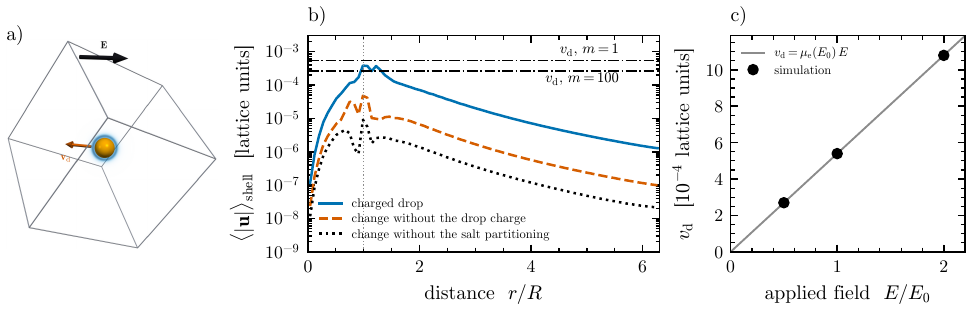}
  \caption{\ftitle{Charged drop in an applied field.}
  \fsub{a} Drop (orange, $\phi = 0$ surface) and counterion cloud (blue) in the periodic cell (grey) at \qty{10}{\milli\molar} and $m = 1$. The arrows show the directions of the applied field $\vc{E}$ along $(1,1,1)$ and the drop velocity $\vc{v}_{\mathrm{d}}$.
  \fsub{b} Radial profile of the shell-averaged fluid speed around the charged drop without an applied field ($m = 1$, \qty{10}{\milli\molar}). Also shown: the magnitude of its change when the drop charge is removed, and of the further change when the salt does not partition. The three runs are compared at the same time step and start from the same initial state.
  Dotted: drop radius $R$.
  Dash-dotted: drop velocity $v_{\mathrm{d}}$ under the field $E_0$ at $m = 1$ and $m = 100$.
  \fsub{c} Drop velocity $v_{\mathrm{d}}$ at fields $E_0/2$, $E_0$ and $2E_0$ for the charged drop at \qty{10}{\milli\molar} and $m = 1$.
  The line gives the linear response predicted by the mobility measured at $E_0$.}
  \label{fig:drop-test}
\end{figure*}

\subsection{Electro-osmotic flow along a partitioning interface}
\label{sec:planar-slip}

To check the spatial distribution of the fluid force in \cref{eq:model-force}, we apply an electric field parallel to the slab of \cref{sec:planar-analytic}.
With all quantities invariant along the slab, the steady Stokes equation reduces to $\partial_y(\eta\,\partial_y u_x) = -\rho_e E_x$.
Integrating this equation twice with the simulated charge density and viscosity profiles gives a reference for the flow. Periodicity fixes one integration constant, and setting the mass-weighted mean velocity to zero fixes the other.
Using the simulated charge profile isolates the accuracy of the force and fluid solvers from errors in ion partitioning.
We use the transfer energies of the charged-drop test, $\sgOpDGSalt\,\kT$ for the salt and $-\sgOpDG\,\kT$ for the carrier, and vary the viscosity ratio $m = \eta_a/\eta_b$ over three decades.

The simulated velocity matches the reference at all viscosity ratios from $m = 0.1$ to $100$ (\cref{fig:slip}). At large $m$, the slab moves almost rigidly and the shear is concentrated in the interface and the outer diffuse layer, so that the agreement there tests the distribution of the force across the interface.

\subsection{Three-dimensional test: a charged drop}
\label{sec:drop-test}

\begin{figure}[t]
  \centering
  \includegraphics[width=\columnwidth]{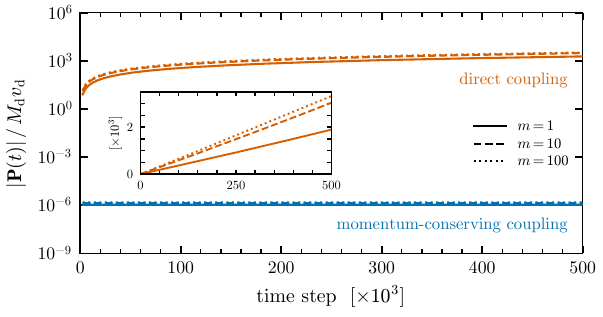}
  \caption{\ftitle{Total fluid momentum under the two couplings.}
  Magnitude of the total fluid momentum, normalised by the drop momentum $M_{\mathrm{d}}v_{\mathrm{d}}$ under the field, with $M_{\mathrm{d}}$ the mass of the drop, as a function of the number of time steps after the field is switched on. Both couplings start from the same equilibrated drop without a field. The same charged drop is simulated at $m = 1$ (solid), $10$ (dashed) and $100$ (dotted) with the direct coupling (vermilion) and the momentum-conserving coupling (blue).
  Inset: direct coupling on a linear scale, in the same units.}
  \label{fig:momentum}
\end{figure}

We next test the coupled model at a curved, moving interface by applying an electric field to a charged drop.
The drop is a sphere of fluid $a$, with radius $R \approx \sgDropRadiusCells$ cells, centred in a periodic D3Q27 box of $\sgBoxCells^{3}$ cells and surrounded by fluid $b$, which contains a symmetric monovalent electrolyte.
Both salt ions are excluded from the drop by a transfer energy of $\sgOpDGSalt\,\kT$, comparable to those reported in molecular dynamics simulations of small ions transferring between water and an organic solvent~\cite{wick08a,darvas13a}.
A third species, the anionic carrier, has a transfer energy of $-\sgOpDG\,\kT$. It is confined to the drop and gives it a negative charge, which is balanced by extra salt cations in the box.
We first equilibrate the drop without a field, then apply a weak field, $eE_0\,\delta x/\kT = \sgDropFieldReduced$, along the $(1,1,1)$ diagonal.
The drop velocity $v_{\mathrm{d}}$ is measured relative to the far-field fluid.
The full parameter table of the drop is given in \cref{SI-tab:drop}.

The interface width and transfer energies place the test well beyond the stability limits of the linearised flux and the exponential average (dotted line in \cref{fig:feasible}).
At this diffusivity, the exponential average would need orders of magnitude more ion updates than fluid updates.
The test lies just within the stability limit of the Scharfetter--Gummel flux for an aligned planar interface and beyond its unconditional positivity limit, but no negative densities occur.
The limits for inclined and spherical interfaces also lie above the diffusivity used here (\cref{SI-tab:inclined}).

Without a field, the flow is a stationary spurious circulation, driven by the discretisation of the interfacial tension at a curved interface (\cref{fig:drop-test}(b))~\cite{leclaire11a,leclaire12a}.
The ions add little to it. Removing the drop charge or the salt partitioning changes the speed by about an order of magnitude less than the speed itself.
The ion densities and the potential of the field-free drop agree closely with the Poisson--Boltzmann equilibrium of the diffuse drop, except for an excess of carrier outside the drop that we attribute to the circulation (\cref{SI-fig:drop-pb}).

The simulations remain stable under the applied field.
The spurious circulation is about as fast as the drop (dash-dotted lines in \cref{fig:drop-test}(b)), but it adds no offset to the measured velocity.
The drop's velocity relative to the far-field fluid is proportional to the field over the range tested (\cref{fig:drop-test}(c)), whereas a contribution from the field-independent circulation would not scale with the field.

\begin{figure}[t]
  \centering
  \includegraphics[width=\columnwidth]{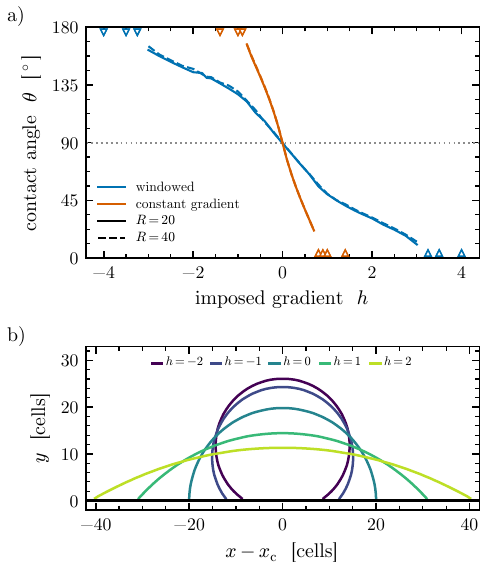}
  \caption{\ftitle{Contact angle.}
  \fsub{a} Contact angle $\theta$ of a sessile drop of fluid $a$, measured inside the drop, as a function of the imposed gradient $h$ for the windowed condition, \cref{eq:wetting-ghost}, and the constant-gradient condition, for the drop radii $R = 20$ (solid) and $R = 40$ (dashed).
  Triangles: complete dewetting (top) or wetting (bottom), without a finite contact angle.
  \fsub{b} $\phi = 0$ contours of drops with $R = 20$ under the windowed condition for five values of $h$.}
  \label{fig:wetting-angle}
\end{figure}

\subsection{Momentum conservation in a periodic box}
\label{sec:planar-flow}

The applied field drives a steady ion flux through the drop interface. This tests whether the transfer-energy forces on the ions and on the fluid cancel on the lattice.
We compare two discretisations of the fluid force in \cref{eq:model-force-continuum}, starting from the same drop configuration.
The momentum-conserving coupling, \cref{eq:model-force}, discretises the osmotic--electric form, in which these forces have already cancelled.
The direct coupling discretises the friction form. It takes the friction from the Scharfetter--Gummel transport flux and adds the reaction $\sum_i g_i n_i\nabla\phi$ with a cell-centred gradient (\cref{sec:model-coupling}).
The direct coupling is not the scheme of Refs.~\cite{rotenberg10a,rivas18a}, and whether those schemes conserve momentum with Scharfetter--Gummel transport is not tested here.

Discretising the fluid force after the transfer-energy terms cancel keeps the total momentum at its small initial value from the field-free state (\cref{fig:momentum}). With the direct coupling, the momentum increases at a constant rate after the field is switched on and soon exceeds the drop momentum by orders of magnitude.
\section{Wetting boundary}
\label{sec:wetting}

\begin{figure}[t]
  \centering
  \includegraphics[width=\columnwidth]{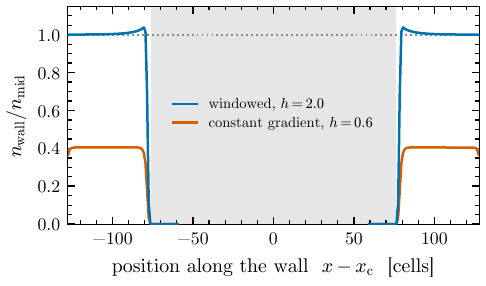}
  \caption{\ftitle{Ions next to a wetting wall.}
  Salt density along the cell row next to the wall, normalised by the density at the same position along the channel midline, as a function of the position along the wall measured from the channel centre $x_\mathrm{c}$. The windowed condition uses $h = 2.0$ and the constant-gradient condition uses $h = 0.6$.
  Both gradients give similar contact angles (\cref{fig:wetting-angle}(a)).
  Grey: fluid $a$ at the wall, between the two contact lines. The ratio is shown only where the channel midline is in fluid $b$.}
  \label{fig:wetting-ions}
\end{figure}

At a solid wall, the model needs a wetting condition that sets the contact angle.
Diffuse-interface models do this through fictitious colour values at wall nodes~\cite{latvakokko05b}, a prescribed wall-normal gradient of the phase field~\cite{briant04a,briant04b}, or a geometric condition~\cite{ding07a}. Colour-gradient models can also rotate the interface normal near the wall~\cite{leclaire17a,akai18a}.
A condition that acts along the whole wall, such as the constant gradient, draws a thin film of the wetting fluid along the wall, even where the bulk is occupied by the other fluid.
For the two fluids alone, this film is a small change of the phase field next to the wall.
With ions it has a larger effect. Through the solvation term $g_i\phi$ in \cref{eq:model-U}, a shift of $\phi$ away from its bulk value changes the ion energy by a fraction of the transfer energy. The film thereby depletes or enriches ions along the whole wall, even when the wall carries no charge.
This layer is a consequence of the boundary condition and not of the physics of the wall.

We therefore restrict the prescribed gradient to the region where the interface meets the wall.
The constant-gradient condition sets the phase field at each solid ghost node so that its gradient along the link $\boldsymbol\ell$ from the neighbouring fluid node $nb$ equals the prescribed value $h$.
The windowed condition multiplies this gradient by a function of the local phase field that vanishes in the bulk phases,
\begin{equation}
  \begin{gathered}
  \phi_{\mathrm{ghost}} \;=\; \min\!\Big(1,\, \max\!\big({-1},\; \phi_{nb} + h\,|\boldsymbol\ell|\,f(\phi_{nb})\big)\Big), \\
  f(\phi) \;=\; \max\!\left(0,\; 1 - \frac{|\phi|}{\phi_t}\right).
  \end{gathered}
  \label{eq:wetting-ghost}
\end{equation}
The tent function $f$ is one at $\phi=0$ and reduces the imposed gradient to zero at $|\phi|\geq\phi_t$. We set $\phi_t=0.95$ to allow for bulk values slightly below $|\phi|=1$.
Setting $f\equiv 1$ and removing the bound recovers the constant-gradient condition. The supplementary material compares the effects of the bound and different choices of $f$.
The window does not depend on how the wall sets the phase field. It only restricts where the wall acts, and it can therefore be applied to any wetting scheme that acts along the whole wall, such as the wetting condition of free-energy lattice-Boltzmann models~\cite{briant04a,briant04b}.
We set each ghost value once along the discrete wall normal. At a flat wall this is an axis link with $|\boldsymbol\ell| = 1$.
The perturbation and recolouring steps use the ghost values to evaluate $\nabla\phi$ (\cref{eq:model-perturbation,eq:model-recolour}), and the ions respond to the resulting phase field at the fluid nodes next to the wall.

Like the cubic wall energy of \citeauthor{jacqmin00a}~\cite{jacqmin00a}, the windowed condition acts only near the contact line.
It prescribes a gradient and not a contact angle. The angle results from the balance of forces at the contact line and has to be measured for each $h$.
Forces from the ions can shift this balance, so we first measure the relation between the gradient and the contact angle without ions. We then compare the effect of the two gradient conditions on the ion distribution.

We measure the contact angle of a two-dimensional sessile drop by fitting a circle to the $\phi = 0$ contour, excluding the four cell rows closest to the wall.
We measure near-wall ion densities in a two-dimensional channel with fluid $a$ in the middle and fluid $b$ on both sides, giving two contact lines at each wall.
The channel contains the salt of \cref{sec:drop-test}, which is excluded from fluid $a$. The test uses the Scharfetter--Gummel flux and the momentum-conserving coupling and is run without an applied field.
\Cref{SI-tab:parameters} lists the parameters of both tests.

Both conditions cover contact angles from a nearly round drop to a shallow cap (\cref{fig:wetting-angle}).
Under the windowed condition, the angle varies smoothly with $h$ and depends only weakly on the drop size.
It reaches a given angle at a larger $h$ than the constant-gradient condition. The two conditions are therefore compared below at different $h$ and at similar contact angles.

\Cref{fig:wetting-ions} compares the salt density next to the wall for the two conditions at similar contact angles.
With the windowed condition, the density at the wall equals that in the bulk, apart from a small deviation close to the contact line.
With the constant gradient, the salt is depleted along the whole wall, also far from the contact line.

\section{Conclusion}
\label{sec:conclusion}

A large transfer energy across a thin diffuse interface affects three parts of a lattice electrokinetic model: the ion flux, the force on the fluid and the wetting condition.
The fluxes of existing models limit the transfer energy. At an interface about four cells wide, the linearised flux can give negative densities above about $\sgLimitLinKT\,\kT$ at any diffusivity. At the raised ion diffusivity of the tests, the exponential average becomes unstable above about $\sgLimitExpKT\,\kT$.
The Scharfetter--Gummel flux and the harmonic mean, in contrast, recover equilibrium at transfer energies up to $30\,\kT$ with one ion update per fluid step (\cref{fig:planar}).
The harmonic mean retains a stability limit close to that for pure diffusion and gives the smallest error in the weakly driven barrier test.
The Scharfetter--Gummel flux reproduces the steady flux for the piecewise-linear barrier at all forces tested, with a tighter time-step limit as the potential drop per link increases (\cref{fig:feasible,fig:barrier}).
An existing code adopts it by changing only its flux formula, at about $\sgCostSGOverheadPct\,\%$ more wall time per step.
These results concern transport on a given phase field and also apply to other diffuse-interface methods.

The transfer energy also pushes ions and fluid in opposite directions with large forces. Cancelling these forces before discretising eliminates momentum drift in the periodic drop test. The same coupling gives the Stokes velocity profile for planar electro-osmotic flow when supplied with the simulated charge and viscosity profiles (\cref{fig:momentum,fig:slip}).
The coupling force sums to zero over the box by construction. Whether the fluid then conserves momentum also depends on how the fluid solver applies a force, which differs between lattice-Boltzmann models.
Spurious circulation at the curved drop interface can still carry ions into the phase from which they are largely excluded (\cref{fig:drop-test,SI-fig:drop-pb}).

At a wall, a large transfer energy makes the ions sensitive to small changes of the phase field. Localising the prescribed gradient lets us vary the contact angle while preserving bulk ion densities along the wall away from the contact line (\cref{fig:wetting-angle,fig:wetting-ions}). The window applies to any wetting scheme that acts along the whole wall.

A permittivity contrast between the fluids would add image charges and the different screening lengths of the two phases. It would also require the self-energy of the ions across the interface, where the permittivity varies smoothly.
A solvation energy that depends on both the phase field and its gradient could describe surface-active ions that charge the interface through adsorption.
Where a contact line meets a charged wall, the force of the ions on the fluid is in general not a gradient, and a static pressure cannot balance it.
Coupling the phase field to the ionic chemical potentials would include the ionic contribution to the interfacial tension and allow tests of electrocapillarity and electrically driven deformation of contact lines.

Applications could include electrohydrodynamics of drops at finite Debye length, electrokinetic two-phase flow in porous media and ion transport across flowing liquid--liquid interfaces.

\section*{Supplementary Material}
The supplementary material gives the test parameters (\cref{SI-tab:parameters,SI-tab:drop}), derivations for the fluid model and link discretisation, and numerical checks of stability, accuracy and computational cost. It also details the direct coupling, the effects of upwind advection, the wetting condition and the names of the fluxes in the released code.

\begin{acknowledgments}
This work was funded by the Deutsche Forschungsgemeinschaft (DFG, German Research Foundation) under Germany's Excellence Strategy through the Cluster of Excellence EXC 2075 SimTech (grant no.~390740016).
Computational resources were provided by the state of Baden-W\"urttemberg through bwHPC, by the High Performance and Cloud Computing Group at the Zentrum f\"ur Datenverarbeitung of the University of T\"ubingen, and by the DFG through grants INST 35/1597-1 FUGG, INST 41/1148-1 (grant no.~492175459) and project no.~455787709 (bwForCluster BinAC 2).
\end{acknowledgments}

\section*{Author Declarations}
\subsection*{Conflict of Interest}
The authors have no conflicts to disclose.

\subsection*{Author Contributions}
\textbf{Alexander Reinauer:} Conceptualization, data curation, formal analysis, investigation, methodology, software, validation, visualization, and writing -- original draft.

\textbf{Christian Holm:} Supervision and writing -- review \& editing.

\subsection*{AI Use Disclosure}
The authors used GitHub Copilot, Anthropic Claude Code and OpenAI Codex to assist with development of analysis scripts and editing of the manuscript. After using these tools, the authors reviewed and edited the content carefully and take full responsibility for the content of the published article.

\section*{Data Availability}
The library source code, the test scripts and parameters, and the data underlying all figures and tables are openly available in DaRUS at \href{https://doi.org/10.18419/DARUS-6732}{10.18419/DARUS-6732}~\cite{reinauer26d}.

\bibliography{reinauer_colorgradient,manual}

\end{document}

\raggedbottom

\title{Supplementary Material: \papertitle}

\author{Alexander Reinauer}
\affiliation{Institute for Computational Physics, University of Stuttgart, Stuttgart,
Germany}
\author{Christian Holm}
\affiliation{Institute for Computational Physics, University of Stuttgart, Stuttgart,
Germany}

\date{\today}

\maketitle

\label{sec:supplementary}

\FloatBarrier
\subsection*{Parameters of the tests}
\begin{table}[!htb]
  \centering
  \caption{\ftitle{Parameters of the tests.}
  Values are in lattice units unless stated otherwise.
  The tests use ion diffusivity $D = \sgDiffusionLu$, relative permittivity $\varepsilon_r = 80$, thermal energy $\kT = \sgKTLu$, Bjerrum length $l_B = \sgBjerrumLu$, fluid density $\rho = \sgFluidDensityLu$ in both fluids and lattice spacing \qty{\sgCellSize}{\nano\meter}.
  For planar tests, the first box dimension is parallel to the interface and the second is normal to it.
  In the planar partition tests, both ions of the monovalent salt have transfer energy $+\dG$, and the carrier is a monovalent anion with transfer energy $-\dG$ (\cref{M-sec:planar-analytic} of the main text).}
  \label{tab:parameters}
  \begin{tabular}{@{}llll@{}}
    \toprule
    test (figure) & geometry & interface & ions and driving \\
    \midrule
    \parbox[t]{3.2cm}{\raggedright planar equilibrium (\cref{M-fig:planar})} & \parbox[t]{3.6cm}{\raggedright D2Q9, $8\times160$, two flat interfaces} & \parbox[t]{2.6cm}{\raggedright $\beta = 0.97$, $\wninety \approx 3.6$, $\sigma_0 = 0.01$, $m = 1$, $\eta_b = \sgEtaOuterLu$} & \parbox[t]{6.6cm}{\raggedright salt and carrier, $\dG = 2$, $8$, $30\,\kT$, \qty{10}{\milli\molar}, $2\times10^{5}$ steps} \\[2pt]
    \parbox[t]{3.2cm}{\raggedright partition error (\cref{M-fig:partition}), linearised and SG} & \parbox[t]{3.6cm}{\raggedright D2Q9, $4\times128$, frozen $\tanh$ slab, no flow} & \parbox[t]{2.6cm}{\raggedright $\wninety = 1$ to $16$} & \parbox[t]{6.6cm}{\raggedright salt and carrier, $\dG = 8\,\kT$ at 18 widths and $15\,\kT$ at six widths} \\[2pt]
    \parbox[t]{3.2cm}{\raggedright frozen-slab sweep (\cref{M-fig:partition,M-fig:feasible,fig:feasible-map})} & \parbox[t]{3.6cm}{\raggedright D2Q9, $4\times128$, frozen $\tanh$ slab, no flow} & \parbox[t]{2.6cm}{\raggedright $\wninety = 2$ to $12$} & \parbox[t]{6.6cm}{\raggedright salt and carrier, $\dG = 8$ to $40\,\kT$, up to $2\times10^{5}$ steps} \\[2pt]
    \parbox[t]{3.2cm}{\raggedright barrier flux (\cref{M-fig:barrier,fig:drift})} & \parbox[t]{3.6cm}{\raggedright frozen periodic $\tanh$ barrier, period $L_x = \sgBarrierPeriod$} & \parbox[t]{2.6cm}{\raggedright width varied in \cref{M-fig:barrier}(a), as in the 3D test in \cref{M-fig:barrier}(b) and \cref{fig:drift}} & \parbox[t]{6.6cm}{\raggedright tracer, $\dG = 8$, $16$, $30\,\kT$, force $F = \sgBarrierForce\,\kT$ per cell in \cref{M-fig:barrier}(a)} \\[2pt]
    \parbox[t]{3.2cm}{\raggedright electro-osmotic flow (\cref{M-fig:slip})} & \parbox[t]{3.6cm}{\raggedright D2Q9, $8\times160$, planar slab} & \parbox[t]{2.6cm}{\raggedright as in the planar test, $\eta_b = \sgEtaOuterLu$} & \parbox[t]{6.6cm}{\raggedright salt $\sgOpDGSalt\,\kT$, carrier $-\sgOpDG\,\kT$, \qty{10}{\milli\molar}, $m = 0.1$ to $100$, field $E_0/\sqrt3$ along the slab ($E_0$ of \cref{tab:drop}), $2\times10^{5}$ steps without and with the field} \\[2pt]
    \parbox[t]{3.2cm}{\raggedright momentum (\cref{M-fig:momentum})} & \parbox[t]{3.6cm}{\raggedright charged drop of \cref{tab:drop}} & \parbox[t]{2.6cm}{\raggedright as in the 3D test} & \parbox[t]{6.6cm}{\raggedright \qty{10}{\milli\molar}, $m = 1$, $10$, $100$, field $E_0$} \\[2pt]
    \parbox[t]{3.2cm}{\raggedright sharp interface (\cref{fig:sharp})} & \parbox[t]{3.6cm}{\raggedright D2Q9, $4\times640$ (\qty{10}{\milli\molar}) and $4\times1320$ (\qty{1}{\milli\molar}), both phases with electroneutral bulks} & \parbox[t]{2.6cm}{\raggedright as in the planar test} & \parbox[t]{6.6cm}{\raggedright one salt, $\dG_{+} = 1\,\kT$, $\dG_{-} = 5\,\kT$, \qty{10}{\milli\molar} and \qty{1}{\milli\molar} in phase $b$} \\[2pt]
    \parbox[t]{3.2cm}{\raggedright wetting (\cref{M-fig:wetting-angle,M-fig:wetting-ions})} & \parbox[t]{3.6cm}{\raggedright D2Q9, walls at the bottom and top, periodic along the wall. Sessile drop in an $8R\times2.5R$ box, $R = 20$, $40$. Channel $256\times64$ with fluid $a$ in the middle half} & \parbox[t]{2.6cm}{\raggedright $\beta = 0.99$, $\sigma_0 = 0.01$, $m = 1$, $\phi_t = 0.95$} & \parbox[t]{6.6cm}{\raggedright drop: no ions. Channel: salt $\sgOpDGSalt\,\kT$, \qty{10}{\milli\molar} in fluid $b$, no field. No slip and no ion flux at walls} \\[2pt]
    \bottomrule
  \end{tabular}
\end{table}

\begin{table}[!htb]
  \centering
  \caption{\ftitle{Parameters of the charged drop.}
  Lattice units unless stated otherwise.
  The parameters of all other tests are listed in \cref{tab:parameters}.}
  \label{tab:drop}
    \begin{tabular}{@{}lc@{}}
    \toprule
    parameter & value \\
    \midrule
    stencil, box & D3Q27, $\sgBoxCells^{3}$ cells \\
    lattice spacing $\delta x$ & \qty{\sgCellSize}{\nano\meter} \\
    time step $\delta t$ & \qty{\sgTimeStepPs}{\pico\second} \\
    thermal energy $\kT$ & $\sgKTLu$ \\
    Bjerrum length $l_B$ & $\sgBjerrumLu$ (\qty{\sgBjerrumNm}{\nano\meter}) \\
    fluid density $\rho$ (both fluids) & $\sgFluidDensityLu$ \\
    drop radius $R$ (equal volume) & $\sgDropRadiusCells$ \\
    recolouring $\beta$ & $\sgOpBeta$ \\
    interface width $\wninety$ & $\sgDropletWidth$ \\
    tension parameter $\sigma_0$ & $0.01$ \\
    interfacial tension $\sigma$ (Young--Laplace) & $\sgSurfaceTension$ \\
    outer viscosity $\eta_b$ & $\sgEtaOuterLu$ (\qty[parse-numbers=false]{\sgEtaOuterSIRounded}{\pascal\second}) \\
    viscosity ratio $m = \eta_a/\eta_b$ & $0.1$, $1$, $10$, $100$ \\
    ion diffusivity $D$ & $\sgDiffusionLu$ (\qty[parse-numbers=false]{\sgDiffusionSI}{\meter\squared\per\second}) \\
    Schmidt number $\eta_b/(\rho D)$ & $\sgSchmidtOuter$ \\
    relative permittivity $\varepsilon_r$ & $80$ \\
    salt concentration & \qtyrange{1}{20}{\milli\molar} \\
    transfer energy of the salt ions & $\sgOpDGSalt\,\kT$ \\
    transfer energy of the carrier & $-\sgOpDG\,\kT$ \\
    drop charge $Q$ & $\sgQStarAsymptote\,e$ \\
    reduced field $eE_0\,\delta x/\kT$ & $\sgDropFieldReduced$ \\
    field direction & $(1,1,1)$ \\
    steps without the field & $\sgStaticBudget$ \\
    steps with the field & $\sgDynamicBudget$ \\
    \bottomrule
  \end{tabular}
\end{table}

\FloatBarrier
\subsection*{Interpolation of the relaxation rate}
We interpolate the relaxation rate of \cref{M-sec:model-cg} across the interface using
\begin{equation}
  \omega(\phi) \;=\;
  \begin{cases}
    \omega_a, & \phi > \delta,\\
    \bar\omega + c_{1+}\phi + c_{2+}\phi^{2}, & 0 < \phi \le \delta,\\
    \bar\omega + c_{1-}\phi + c_{2-}\phi^{2}, & -\delta \le \phi \le 0,\\
    \omega_b, & \phi < -\delta,
  \end{cases}
  \label{eq:model-omega}
\end{equation}
where $\delta = 0.1$ and $\bar\omega = \tfrac{2\omega_a\omega_b}{\omega_a + \omega_b}$ is the harmonic mean at $\phi = 0$. The coefficients are $c_{1+} = \tfrac{2\left(\omega_a - \bar\omega\right)}{\delta}$, $c_{2+} = -\tfrac{c_{1+}}{2\delta}$, $c_{1-} = \tfrac{2\left(\bar\omega - \omega_b\right)}{\delta}$ and $c_{2-} = \tfrac{c_{1-}}{2\delta}$. This choice makes $\omega$ and its derivative continuous at $\phi = \pm\delta$~\cite{grunau93a,reis07a}.

\FloatBarrier
\subsection*{Exchange of the solvation force between the colours}
Besides the net force of \cref{M-eq:model-force}, the solvation term $g_i n_i\phi$ pushes the two colours in opposite directions. The implementation applies this as a pair of opposing forces,
\begin{equation}
  \vc{F}_a^{\mathrm{solv}} \;=\; -\vc{F}_b^{\mathrm{solv}}
  \;=\; -\sum_i g_i\,\frac{1-\phi^{2}}{2}\,\nabla n_i .
  \label{eq:model-solv-exchange}
\end{equation}
Guo's forcing term is linear in the force, and the collision uses the same velocity for both colours (\cref{M-eq:model-u}). The two forces therefore cancel in each lattice cell and do not change the dynamics.

\FloatBarrier
\subsection*{Consistency of the link flux}
Expanding $n_{nb} = n_C + \delta x\,\partial n + \dots$ and $\dU = \delta x\,\partial U + \dots$ along the link gives
\begin{equation}
  \begin{split}
  n_C a - n_{nb} b \;=\; {}& n_C\,[a(0) - b(0)] \\
  &- \delta x\,\big[\,b(0)\,\partial n - n_C\,(a'(0) - b'(0))\,\partial U\,\big] + O(\delta x^{2}).
  \end{split}
  \label{eq:disc-consistency}
\end{equation}
Matching to $-\delta x\,(\partial n + n_C\,\partial U)$ requires $a(0) = b(0) = 1$ and $a'(0) - b'(0) = -1$.
With the reverse-link symmetry $a(x) = b(-x)$, this gives $a(x) = 1 - x/2 + O(x^{2})$ and $b(x) = 1 + x/2 + O(x^{2})$.

\FloatBarrier
\subsection*{Spectrum of the link operator}
This section shows that the explicit update is stable whenever it preserves positivity, and that for the fluxes with an exact equilibrium the stability limit on $D$ lies between the positivity limit and twice that value. The link operator $\mathbf{L}$ is defined in \cref{M-eq:disc-operator}.
Since what a cell loses on a link its neighbour gains, every column of $\mathbf{L}$ sums to zero.
A non-negative $\mathbf{1} - \mathbf{L}$ is therefore a transition matrix, whose columns sum to one. The update then cannot increase $\sum_C |n_C|$, so that positivity implies stability.

After $t$ steps, $\vc{n}(t) = (\mathbf{1} - \mathbf{L})^{t}\,\vc{n}(0)$. Each eigenmode is multiplied by $1 - \lambda$ per step, so that stability requires $|1 - \lambda| \leq 1$ for every eigenvalue $\lambda$ of $\mathbf{L}$.
The stationary state corresponds to $\lambda = 0$.
For the fluxes with an exact equilibrium, property (i) of \cref{M-sec:disc-fluxes} is equivalent to $\mathbf{L}_{C,nb}\,e^{-U_{nb}} = \mathbf{L}_{nb,C}\,e^{-U_C}$ on every link. The flux then vanishes on every link separately in the Boltzmann state, the condition known as detailed balance for the transition rates of a Markov chain.
Each link carries a single symmetric conductance $G_{C,nb} = G_{nb,C} = D\,a(\dU)\,e^{-U_C}/(|\boldsymbol\ell|A_0) \geq 0$.
With $\mathsf{W} = \mathrm{diag}(e^{-U})$, the matrix $\mathsf{S} = \mathsf{W}^{-1/2}\mathbf{L}\,\mathsf{W}^{1/2}$ is symmetric, and inserting \cref{M-eq:disc-operator} gives, for any vector $\vc{v}$,
\begin{equation}
  \vc{v}^{\mathsf{T}}\mathsf{S}\,\vc{v}
  \;=\; \frac12\sum_{C}\sum_{\boldsymbol\ell} G_{C,nb}
  \left(v_C\,e^{U_C/2} - v_{nb}\,e^{U_{nb}/2}\right)^{2} \;\geq\; 0 .
  \label{eq:disc-quadratic}
\end{equation}
The eigenvalues of $\mathbf{L}$, which are those of $\mathsf{S}$, are thus real and non-negative. The update is stable if and only if $\lambda_{\max}(\mathbf{L}) \leq 2$, and no mode grows transiently in the norm weighted by $\mathsf{W}^{-1}$.

The largest eigenvalue of the symmetric matrix $\mathsf{S}$, which has the same diagonal as $\mathbf{L}$, is at least its largest diagonal entry.
Conversely, every eigenvalue of $\mathbf{L}$ lies in a Gershgorin disc of radius $\mathbf{L}_{CC}$ around the diagonal entry $\mathbf{L}_{CC}$ of some cell, because the off-diagonal entries of each column are non-positive and sum to $-\mathbf{L}_{CC}$. No eigenvalue therefore exceeds twice the largest diagonal entry.
Since the positivity limit is reached at $\max_C\mathbf{L}_{CC} = 1$ and the stability limit at $\lambda_{\max} = 2$, the stability limit on $D$ lies between the positivity limit and twice that value.

For the linearised flux, detailed balance does not hold where the potential varies. Its operator can then in general not be symmetrised, its eigenvalues can be complex, and perturbations can grow transiently even when every eigenvalue satisfies $|1-\lambda| \leq 1$.

\FloatBarrier
\subsection*{Diagonal of the link operator at a planar interface}
For a planar interface normal to a lattice axis, the weights of links with normal component $+1$ sum to one in \cref{M-eq:disc-diagonal}. On D2Q9, one axis link and two diagonal links give $(1 + \sqrt2)/A_0 = 1$. On D3Q27, one axis link, four edge links and four corner links give $(1 + 2\sqrt2 + 4/\sqrt3)/A_0 = 1$.
The weights for normal component $-1$ also sum to one. Thus $a(s)$ and $a(-s)$ enter with unit weight in the local linear-profile estimate, and the in-plane links contribute
\begin{equation}
  c_\perp \;=\; \frac{1}{A_0}\sum_{\boldsymbol\ell\perp}\frac{1}{|\boldsymbol\ell|}
  \;=\;
  \begin{cases}
    \dfrac{2}{1+\sqrt2}, & \text{D2Q9},\\[8pt]
    \dfrac{6(2+\sqrt2)}{3+6\sqrt2+4\sqrt3}, & \text{D3Q27},
  \end{cases}
  \label{eq:disc-cperp}
\end{equation}
from two axis links on D2Q9, with $A_0 = 1+\sqrt2$, and four axis and four face-diagonal links on D3Q27, with $A_0 = (3+6\sqrt2+4\sqrt3)/3$.

\FloatBarrier
\subsection*{Stability limits for inclined and curved interfaces}
\begin{table}[!htb]
  \centering
  \caption{\ftitle{Stability limits for inclined and curved interfaces.}
  Largest stable lattice diffusivity of the Scharfetter--Gummel update, computed as $2/\lambda_{\max}(\mathbf{L})$ with $\mathbf{L}$ assembled at $D = 1$ (\cref{M-eq:disc-operator}). Planar $\tanh$ interfaces have the width and transfer energy of the three-dimensional test, $\wninety = \sgDropletWidth$ and $\dG = \sgOpDG\,\kT$, on D2Q9 and D3Q27.
  Aligned: normal along a lattice axis.
  Inclined: normals along $(1,1)$ and $(2,1)$ on D2Q9 and $(1,1,0)$ and $(1,1,1)$ on D3Q27.
  For each orientation, the interface passes through a cell centre or lies half a cell away from it.
  Sphere: a $\tanh$ drop of radius $R$ from \cref{tab:drop}, represented here by a fixed profile in a $40^{3}$ periodic D3Q27 box. The sphere is positioned with its centre at either a cell centre or a cell corner, and the species is either confined to the drop ($-\dG$) or excluded from it ($+\dG$).}
  \label{tab:inclined}
  \begin{ruledtabular}
  \begin{tabular}{lc}
    interface & stability edge \\
    \colrule
    aligned & $\sgInclEdgeAlignedMin$ to $\sgInclEdgeAlignedMax$ \\
    inclined & $\sgInclEdgeInclinedMin$ to $\sgInclEdgeInclinedMax$ \\
    sphere, confined & $\sgInclEdgeSphereConfinedMin$ to $\sgInclEdgeSphereConfinedMax$ \\
    sphere, excluded & $\sgInclEdgeSphereExcludedMin$ to $\sgInclEdgeSphereExcludedMax$ \\
    diffusivity of this work & $\sgDiffusionLu$ \\
  \end{tabular}
  \end{ruledtabular}
\end{table}

The stability limits for inclined interfaces fall within the range for aligned interfaces (\cref{tab:inclined}). The off-axis links encounter larger drops but have smaller weights $1/(|\boldsymbol\ell|A_0)$.
Over the configurations tested, changing the position of the interface relative to the lattice has a larger effect than changing its inclination.
For a spherical interface, the signs of the transfer energy give different limits. For a confined species, the limit exceeds those for the inclined planes and falls within the range for aligned planes. For an excluded species, it is below all the planar limits.
All of these limits exceed the diffusivity used here, although only slightly for the excluded species.
The limits in \cref{tab:inclined} are computed with the transfer energy of the carrier. In the drop test, the excluded species is the salt, which has half this transfer energy (\cref{M-sec:drop-test}). Its margin is therefore larger than the row for the excluded species suggests.

\FloatBarrier
\subsection*{Cost of the flux and coupling schemes}
\begin{table}[!htb]
  \centering
  \caption{\ftitle{Cost of one time step on the GPU.}
  Charged drop of \cref{M-sec:drop-test} ($160^3$, D3Q27, three species) on an NVIDIA GeForce RTX 3080 Ti.
  SG: Scharfetter--Gummel flux.
  The column labelled coupling indicates the direct or momentum-conserving scheme.
  GPU kernel times are reported for the lattice-Boltzmann step with phase field (LB), the ion step, its flux kernel, the force kernel and the total.
  Wall time per step and peak memory are measured for the whole run.
  Runs with the linearised flux diverge. Their timings are included for comparison.}
  \label{tab:cost}
  \small
  \setlength{\tabcolsep}{3pt}
  \begin{tabular}{@{}ll S[table-format=2.1] S[table-format=2.1] S[table-format=2.1] S[table-format=1.1] S[table-format=2.1] S[table-format=2.0] S[table-format=1.1]@{}}
    \toprule
    & & \multicolumn{5}{c}{GPU kernel time (\unit{\milli\second})} & {wall time} & {memory} \\
    \cmidrule(lr){3-7}
    flux scheme & coupling & {LB} & {ion step} & {flux kernel} & {force kernel} & {total} & {(\unit{\milli\second})} & {(\unit{\giga\byte})} \\
    \midrule
    \multirow{2}{*}{linearised} & direct & \sgCostLinDirectLb & \sgCostLinDirectIon & \sgCostLinDirectFlux & \sgCostLinDirectForce & \sgCostLinDirectSum & \sgCostLinDirectWall & \sgCostLinDirectMem \\
     & momentum & \sgCostLinMomLb & \sgCostLinMomIon & \sgCostLinMomFlux & \sgCostLinMomForce & \sgCostLinMomSum & \sgCostLinMomWall & \sgCostLinMomMem \\
    \cmidrule(lr){1-9}
    \multirow{2}{*}{SG} & direct & \sgCostSGDirectLb & \sgCostSGDirectIon & \sgCostSGDirectFlux & \sgCostSGDirectForce & \sgCostSGDirectSum & \sgCostSGDirectWall & \sgCostSGDirectMem \\
     & momentum & \sgCostSGMomLb & \sgCostSGMomIon & \sgCostSGMomFlux & \sgCostSGMomForce & \sgCostSGMomSum & \sgCostSGMomWall & \sgCostSGMomMem \\
    \bottomrule
  \end{tabular}
\end{table}

Changing the flux scheme changes the cost of the diffusive flux kernel (\cref{tab:cost}). The Scharfetter--Gummel flux evaluates one exponential per link, increasing the cost of the full step only moderately.
The momentum-conserving coupling replaces the cell-centred solvation gradient with a second link-flux evaluation for each species. This has a small net cost in time, and the extra flux fields increase peak memory.

\FloatBarrier
\subsection*{Comparison with a sharp planar interface}
The closed-form solution for a sharp interface between two electrolytes~\cite{bier08a} applies when both phases have an electroneutral bulk.
We compare it with a lattice simulation of a monovalent salt with cation and anion transfer energies $\dG_{+} = 1\,\kT$ and $\dG_{-} = 5\,\kT$.
Electroneutrality in the bulk of each phase fixes the Donnan potential and the salt partition,
\begin{equation}
  u_a - u_b \;=\; \frac{\dG_{-} - \dG_{+}}{2\kT}, \quad
  \frac{n_a}{n_b} \;=\; \exp\!\left(-\frac{\dG_{+} + \dG_{-}}{2\kT}\right),
  \label{eq:planar-donnan}
\end{equation}
where $u = e\psi/\kT$. In each phase a Gouy--Chapman layer connects the interface to the bulk,
\begin{equation}
  \begin{gathered}
  \tanh\frac{\chi_j(z)}{4} \;=\; \tanh\frac{\chi_j(0)}{4}\,e^{-\kappa_j|z|}, \\
  \kappa_j^{2} \;=\; \frac{2e^{2}n_j}{\varepsilon\kT}, \qquad j = a, b,
  \end{gathered}
  \label{eq:planar-gouy}
\end{equation}
where $\chi_j = u - u_j$ and $z$ is the distance from the interface, positive into phase $a$.
Continuity of the potential, $\chi_b(0) - \chi_a(0) = u_a - u_b$, and of the field, $\kappa_b\sinh[\chi_b(0)/2] = -\kappa_a\sinh[\chi_a(0)/2]$, join the two layers.
The only input is the bulk density of phase $b$, taken from the simulation.
Each phase is at least twelve of its own Debye lengths thick. At a salt concentration of \qty{10}{\milli\molar} in phase $b$, its Debye length is comparable to the interface width. At \qty{1}{\milli\molar}, it is several times the interface width.

\begin{figure}[!htb]
  \centering
  \includegraphics[width=0.56\textwidth]{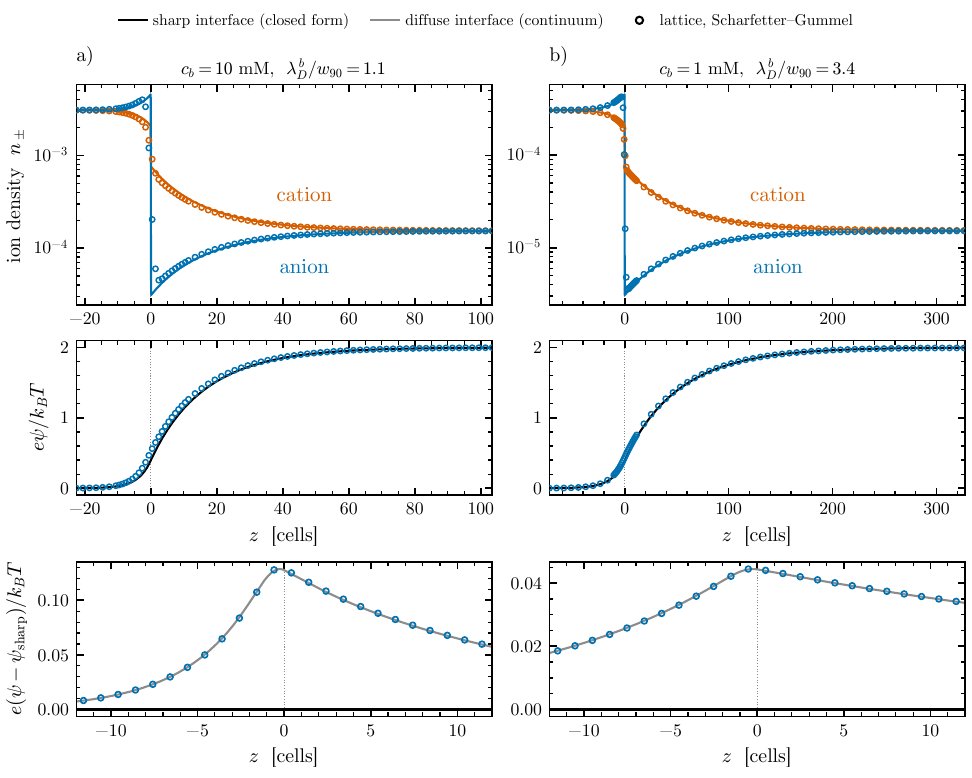}
  \caption{\ftitle{Diffuse and sharp planar interfaces.}
  From top to bottom: cation (orange) and anion (blue) densities, electrostatic potential relative to bulk phase $b$, and the potential difference from the sharp-interface solution near the interface. The coordinate $z$ is positive into phase $a$. The salt has $\dG_{+} = 1\,\kT$ and $\dG_{-} = 5\,\kT$, with a bulk concentration in phase $b$ of \fsub{a} \qty{10}{\milli\molar} and \fsub{b} \qty{1}{\milli\molar}. The simulation uses the Scharfetter--Gummel flux.
  Lines: closed-form sharp-interface solution, \cref{eq:planar-donnan,eq:planar-gouy}, for the measured bulk density of phase $b$, in the colour of each species in the top panels.
  Grey: continuum equilibrium on the simulated diffuse phase field.
  Symbols: lattice.}
  \label{fig:sharp}
\end{figure}

Away from the interface, the lattice agrees with the closed-form solution for the salt partition, Donnan potential and diffuse layers (top and middle of \cref{fig:sharp}).
Within the interface, the lattice densities vary continuously and the potential follows the diffuse-interface equilibrium (grey), slightly above the sharp-interface prediction. The deviation is smaller at \qty{1}{\milli\molar}, where the Debye length is larger relative to the interface width (bottom row).

\FloatBarrier
\subsection*{Frozen-slab sweep over width and transfer energy}

\begin{figure}[H]
  \centering
  \includegraphics[width=0.68\textwidth]{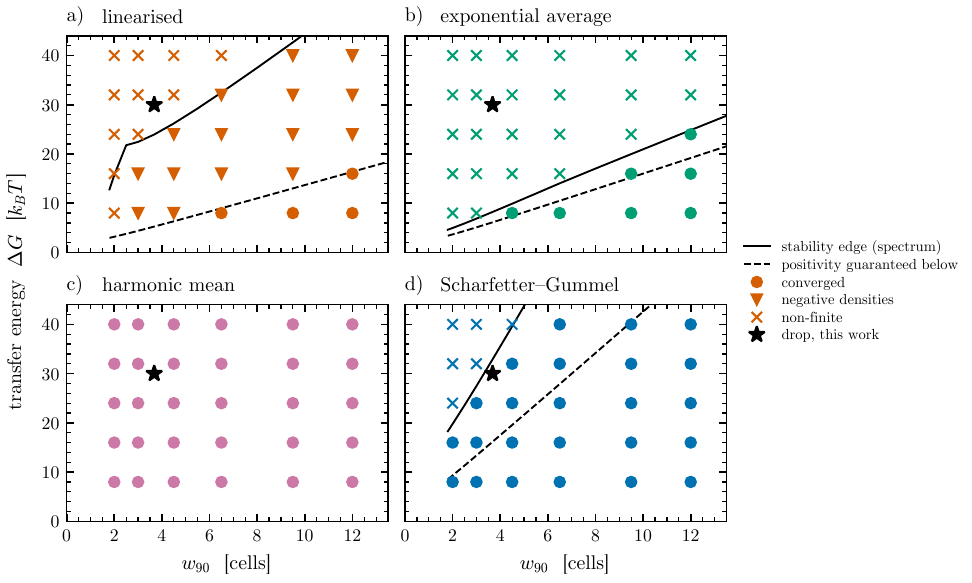}
  \caption{\ftitle{Frozen-slab sweep.}
  Outcome of the relaxation in \cref{M-fig:feasible} at the diffusivity in \cref{tab:parameters}, as a function of interface width and transfer energy for \fsub{a} the linearised flux, \fsub{b} the exponential average, \fsub{c} the harmonic mean and \fsub{d} the Scharfetter--Gummel flux. Filled circles indicate convergence with non-negative densities, triangles indicate convergence with negative densities, and crosses mark runs with non-finite densities.
  A run counts as converged when the relative change in the densities over $10^4$ steps falls below $10^{-11}$. The densities can span up to twenty orders of magnitude.
  Solid line: stability edge, beyond which a nonstationary mode is amplified, $|1 - \lambda| > 1$. For the fluxes with an exact equilibrium this is $\lambda_{\max}(\mathbf{L}) = 2$.
  Dashed line: positivity guaranteed below, $\max_C\mathbf{L}_{CC} = 1$ and $b \geq 0$ (\cref{M-sec:disc-bounds}).
  Neither limit falls within the tested range for the harmonic mean in panel (c).
  Star: the operating point of the three-dimensional test of \cref{M-sec:drop-test}.}
  \label{fig:feasible-map}
\end{figure}

\Cref{M-fig:feasible} evaluates the limits at the interface width of the charged drop. \Cref{fig:feasible-map} evaluates them at the width of each frozen-slab run and shows how the gap between the positivity and stability limits widens as drift grows.
One run of the linearised flux does not follow the stability prediction. At $\wninety=2$ and $\dG=8\,\kT$ it diverges, although the spectrum predicts that all nonstationary modes decay.
The prediction has two limits for this flux. The spectrum is computed from the solvation potential alone, whereas the run also solves for the electrostatic potential in every step. And perturbations can grow transiently even when every mode decays, because the operator of the linearised flux can in general not be symmetrised (see the section on the spectrum of the link operator).
The steady state of the explicit update, $\mathbf{L}\vc{n} = 0$, does not depend on the diffusivity, which sets only how fast the transients decay.
For the fluxes with an exact equilibrium, the runs that converge near the stability limit therefore still reproduce the partition to round-off (\cref{M-fig:partition}).

\FloatBarrier
\subsection*{Barrier flux}
For a profile that varies along one lattice axis, the links that cross a lattice plane all carry the same drop and the same pair of densities, and their weights $1/(|\boldsymbol\ell|A_0)$ sum to one on D2Q9 and D3Q27.
The lattice steady state of the barrier test in \cref{M-sec:planar-barrier} is therefore computed exactly on a one-dimensional chain of links.

\begin{figure}[!htb]
  \centering
  \includegraphics[width=0.75\textwidth]{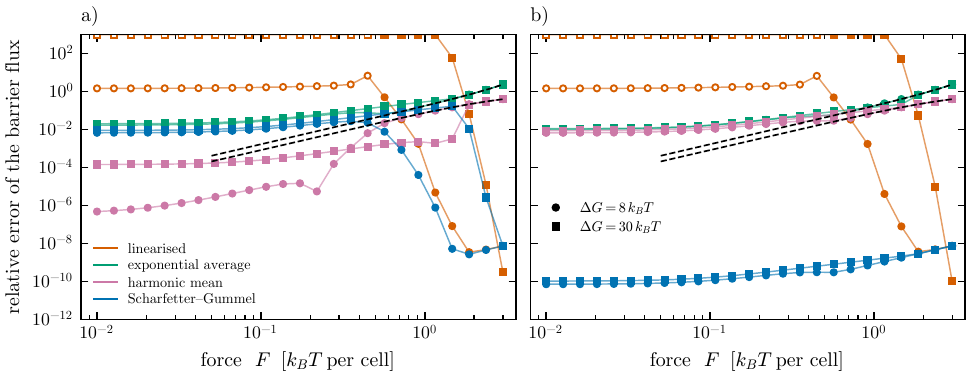}
  \caption{\ftitle{Barrier flux under strong drift.}
  Relative error of the steady flux over the barrier as a function of the uniform force $F$, at the interface width of the three-dimensional test. Symbols indicate $\dG = 8\,\kT$ (circles) and $30\,\kT$ (squares). The reference flux from \cref{M-eq:planar-stratonovich} is evaluated \fsub{a} on the smooth $\tanh$ profile and \fsub{b} on the piecewise-linear potential through the cell centres (\cref{M-fig:barrier}(b)).
  Dashed: drift error of the harmonic mean, $1 - 2\tanh(F/2)/F$, and of the exponential average, $\sinh(F)/F - 1$, in a uniform force.
  Open symbols mark a flux of the opposite sign, and points beyond the axis are drawn on its upper edge.}
  \label{fig:drift}
\end{figure}

\Cref{fig:drift} extends the comparison in \cref{M-fig:barrier}(b) to include the linearised flux and the smooth-barrier reference, with errors shown on a logarithmic scale.
At forces of order $1\,\kT$ per cell, the harmonic mean begins to underestimate the drift enough for the Scharfetter--Gummel flux to be more accurate. The crossover depends on the transfer energy.
The partition error of the linearised flux gives an incorrect density on the high-energy side of the barrier. Its flux can differ from the reference by orders of magnitude or have the opposite sign. At large forces, its exact uniform-force drift makes it accurate again (property (iii) of \cref{M-sec:disc-fluxes}).

\FloatBarrier
\subsection*{Equilibrium of the charged drop}
We compare the partition across the curved drop interface with the spherical Poisson--Boltzmann analogue of \cref{M-eq:planar-pb}.
We solve the reference problem in a sphere with the same volume as the periodic box, using a zero-field boundary at the sphere surface. The calculation uses the radial average of the simulated phase field and preserves the total number of ions of each species. The spherical geometry and averaging are approximations to the original cubic problem.
For the drop at \qty{10}{\milli\molar} and $m = 1$ (\cref{tab:drop}), we initialise each density from the Boltzmann factor of a field-free configuration, normalise it to the total of that species and run for $10^{5}$ steps.
We average the simulated densities over spherical shells of width half a lattice cell.

\begin{figure}[!htb]
  \centering
  \includegraphics[width=\textwidth]{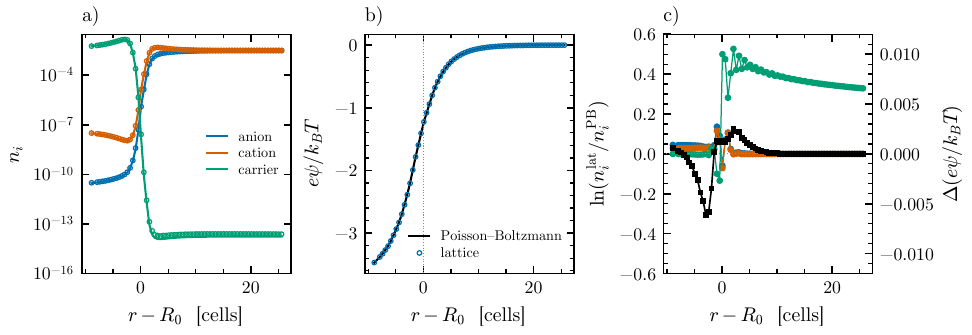}
  \caption{\ftitle{Equilibrium of the charged drop.}
  \fsub{a} Salt and carrier densities, \fsub{b} electrostatic potential, and \fsub{c} natural logarithm of the lattice-to-reference density ratio (left axis, coloured) and potential difference from the reference (right axis, black). The distance from the interface is $r-R_0$, where $R_0$ is the radius at which the shell-averaged phase field crosses zero, close to the equal-volume radius $R$. The drop is at \qty{10}{\milli\molar} and $m = 1$, with no applied field (\cref{tab:drop}).
  Symbols: lattice, averaged over spherical shells.
  Lines: Poisson--Boltzmann equilibrium of the diffuse drop on the simulated phase field.}
  \label{fig:drop-pb}
\end{figure}

The lattice reproduces the partition over many orders of magnitude and the screening of the drop charge (\cref{fig:drop-pb}).
The potential agrees closely everywhere, as do the salt densities in both bulk phases and the carrier density inside the drop.
The salt deviates most in the shells that cut through the interface, where the profiles are steepest and the reference relies on the shell-averaged phase field.
The outer carrier, many orders of magnitude below its density inside the drop, starts near the reference, rises above it within the first quarter of the run and keeps rising slowly until the end of the run.
We attribute this excess to upwind advection by the spurious circulation across the steep links at the interface (\cref{M-fig:drop-test}(b) and the section on advection below).
It has little effect on the potential.

\FloatBarrier
\subsection*{Direct coupling and momentum conservation}
In the direct coupling, we use the transport flux $J_i$ in place of $J^{\mathrm{lin}}_i|_{g_i=0}$ in \cref{M-eq:model-force}. We then add the reaction $\sum_i g_i n_i\nabla\phi$ with a cell-centred gradient.
Without a field, the centred drop is symmetric under inversion about its centre, and so are the phase field, the ion densities and the potential. The force density is then odd under inversion and sums to zero over the periodic box. The direct coupling therefore conserves the total momentum in this state, although its transfer-energy terms do not cancel cell by cell.
The applied field breaks this symmetry. The force summed over the box is then nonzero and approximately constant, which gives the linear growth of the momentum in \cref{M-fig:momentum}.

\FloatBarrier
\subsection*{Advection}
This section estimates how much upwind advection changes the ion densities, first where the density varies smoothly and then across a steep link.
For the first-order upwind flux, the leading spatial discretisation term acts as a numerical diffusivity of $|u|/2$ in lattice units.
At the drop velocities in \cref{M-sec:drop-test}, this estimate lies several orders of magnitude below $D$ where the density varies smoothly. It remains below $D$ at the interfacial flow speeds for all tested viscosity ratios.
Across a link with a large drop $|\dU|$, the upwind flux uses the density of the upstream cell. If that cell lies on the dense side, its density can exceed the dilute-side density by a factor of order $e^{|\dU|}$.
For a steep link, the transport flux that restores the partition is sensitive to the dilute-side density. The relative perturbation to that density scales as $|u|\,e^{|\dU|}/(D|\dU|)$ when flow is from the dense side to the dilute side.
A weak flow across the interface, such as the spurious current, therefore raises the density of a species on the side from which it is excluded (\cref{fig:drop-pb}).

\FloatBarrier
\subsection*{Wetting boundary}
\emph{Window and bound.}
The window of \cref{M-eq:wetting-ghost} is a tent function with threshold $\phi_t = 0.95$, and the ghost value is clipped to $[-1,1]$.
The threshold lies slightly below one because the bulk phases do not reach $|\phi| = 1$ exactly. The maximum in \cref{M-eq:wetting-ghost} sets the gradient to zero for $|\phi| \geq \phi_t$. Without this cutoff, the window would become negative in the bulk phases and reverse the imposed gradient.
We chose the tent window over a quadratic window, $1 - (\phi/\phi_t)^{2}$, because it converges over a wider range of $h$.
For $|h| \leq 1$, clipping does not affect the tent window, and the measured contact angles with and without clipping agree. At larger $|h|$, clipping reduces the effective gradient. The same range of contact angles remains accessible. With clipping, a given angle requires a larger $|h|$ and has a weaker spurious current.

\emph{Convergence and angle measurement.}
We continue each run until the maximum change in $\phi$ and the maximum change in each ion density relative to its mean fall below $10^{-6}$ over $5000$ steps for the drop or $10^{4}$ steps for the channel.
The contact angle follows from the radius and centre height of the circle fitted to the stationary drop contour in \cref{M-sec:wetting}.
At $h = 0$, the small deviation from $90^{\circ}$ provides an indication of the accuracy of the angle measurement.

\FloatBarrier
\subsection*{Names of the fluxes in the code and data}
The code and data call the linearised flux (\cref{M-eq:disc-central}) \texttt{central} or \texttt{linearised}, the Scharfetter--Gummel flux (\cref{M-eq:disc-sg}) \texttt{exponential} or \texttt{sg}, the harmonic mean (\cref{M-eq:disc-harmonic}) \texttt{harmonic}, and the exponential average (\cref{M-eq:disc-capuani}) \texttt{capuani}.
The name \texttt{exponential} thus refers to the Scharfetter--Gummel flux and not to the exponential average.
\FloatBarrier

\bibliography{reinauer_colorgradient,manual}